\documentclass[11pt]{article}
\usepackage[T1]{fontenc}
\usepackage{inconsolata}

\PassOptionsToPackage{dvipsnames,table}{xcolor}
\usepackage[preprint]{acl}

\usepackage{times}
\usepackage{latexsym}
\usepackage{float}

\usepackage[utf8]{inputenc}

\usepackage{microtype}

\usepackage{graphicx}
\usepackage{booktabs}
\usepackage{makecell}
\usepackage{tabularx}

\usepackage{multirow}
\usepackage{amssymb}
\usepackage{placeins}
\usepackage{tikz}
\usepackage{stfloats}
\usepackage{listings}
\usepackage[most]{tcolorbox}
\usetikzlibrary{positioning,calc,arrows.meta}
\definecolor{titleblue}{RGB}{180,205,235}
\definecolor{boxborder}{RGB}{80,80,80}
\definecolor{accentred}{RGB}{190,30,30}
\definecolor{deltacol}{RGB}{197,90,17}
\definecolor{footgray}{RGB}{89,89,89}
\newlength{\panelw}
\newlength{\panelAh}
\newlength{\panelBh}
\def\panelTopY{-1.35}
\tikzset{
  panel/.style={draw=boxborder, rounded corners=2mm, fill=white, line width=0.5pt,
    text width=\panelw, inner sep=2.2mm, align=left, font=\tiny},
  tab/.style={draw=boxborder, rounded corners=1.2mm, fill=titleblue, line width=0.5pt,
    minimum height=3.4mm, inner xsep=1.6mm, inner ysep=0.4mm,
    font=\bfseries\tiny, align=center},
  bar/.style={draw=boxborder, fill=titleblue, line width=0.5pt,
    text width=\panelw, inner sep=1.1mm, align=center, font=\bfseries\scriptsize},
  delta/.style={font=\bfseries\tiny, text=deltacol, align=center},
  foot/.style={text width=\panelw, align=left, font=\tiny, text=footgray},
  head/.style={font=\bfseries\scriptsize, align=center, text width=\panelw},
  sub/.style={font=\tiny, text=footgray, align=center, text width=\panelw},
}
\newcommand{\slab}[1]{\textbf{#1}\\[0.3mm]}
\newcommand{\ph}[1]{\textit{[#1]}}
\newcommand{\rd}[1]{\textcolor{accentred}{#1}}
\newcommand{\hs}{\#\#\#\#}

\newcommand{\colGSMK}[1]{%
  \node[head, anchor=north] (h1) at (#1,0) {GSM8K $\cdot$ \S4};
  \node[sub, anchor=north] (s1) at (h1.south)
    {Qwen2.5-14B-Instruct $\cdot$ lm-evaluation-harness 0.4.11 $\cdot$ 5-shot};
  \node[panel, anchor=north] (a1) at (#1,\panelTopY) {\parbox[t][\panelAh][t]{\panelw}{%
    \slab{Instruction}\texttt{[system] You are Qwen, created by Alibaba Cloud.}\\[1.2mm]%
    \slab{Prompt}%
    \texttt{Q: \ph{few-shot question 1} A: \hs{} 12}\\%
    \texttt{\ldots{} \ph{4 more exemplars, each ending \hs{} n} \ldots}\\%
    \texttt{Q: \ph{target question}}\\%
    \texttt{A: 16-3-4 = 9; 9 $\times$ 2 = 18. \hs{} 18}%
  }};
  \node[tab] at (a1.north) {Plain few-shot (direct answer)};
  \node[bar, below=1.2mm of a1] (ba1) {58.5\%};
  \node[delta, below=0.8mm of ba1] (d1) {$\downarrow$ $\Delta$ = $-$56.0 pp};
  \node[panel, anchor=north] (b1) at ($(d1.south)+(0,-2.0mm)$) {\parbox[t][\panelBh][t]{\panelw}{%
    \slab{Instruction}\texttt{[system] You are an expert problem solver. Think step by step, then state the answer.}\\[1.2mm]%
    \slab{Prompt}%
    \texttt{Q: \ph{same 5 exemplars}}\\%
    \texttt{Q: \ph{target question}}\\%
    \texttt{A: Janet uses 3 + 4 = 7 eggs each day. 16 $-$ 7 = 9 remain. 9 $\times$ 2 = 18.}\\%
    \rd{\texttt{The answer is \$18 per day.}}\\[0.6mm]%
    \rd{\texttt{\hs{} delimiter absent}}%
  }};
  \node[tab] at (b1.north) {Chain-of-thought few-shot};
  \node[bar, below=1.2mm of b1] (bb1) {2.5\%};
  \node[foot, anchor=north west] at ($(bb1.south west)+(0,-2mm)$)
    {Same model $\cdot$ same harness $\cdot$ same 5-shot context. CoT prompt elicits prose; the \hs{} regex finds nothing; parser records 0 for correctly answered items.};
}

\newcommand{\colBelebele}[1]{%
  \node[head, anchor=north] (h2) at (#1,0) {Belebele $\cdot$ \S5.2};
  \node[sub, anchor=north] (s2) at (h2.south)
    {Mistral-7B $\cdot$ two papers $\cdot$ two evaluation regimes};
  \node[panel, anchor=north] (a2) at (#1,\panelTopY) {\parbox[t][\panelAh][t]{\panelw}{%
    \slab{Instruction}\texttt{\ph{canonical reconstruction; template not published}}\\[1.2mm]%
    \slab{Prompt}%
    \texttt{Passage: \ph{reading-comprehension context}}\\%
    \texttt{Question: \ph{question}}\\%
    \texttt{A) \ph{option} B) \ph{option} C) \ph{option} D) \ph{option}}\\%
    \texttt{Answer:}\\[0.8mm]%
    \rd{\texttt{0-shot, no exemplars in context}}\\%
    \rd{\texttt{averaged over 150 languages}}%
  }};
  \node[tab] at (a2.north) {Reka report $\cdot$ 0-shot $\cdot$ multilingual};
  \node[bar, below=1.2mm of a2] (ba2) {32.80};
  \node[delta, below=0.8mm of ba2] (d2) {$\downarrow$ $\Delta$ = $+$46.6 pp};
  \node[panel, anchor=north] (b2) at ($(d2.south)+(0,-2.0mm)$) {\parbox[t][\panelBh][t]{\panelw}{%
    \slab{Instruction}\texttt{\ph{canonical reconstruction; template not published}}\\[1.2mm]%
    \slab{Prompt}%
    \texttt{Example 1: \ph{English passage + question} Answer: B}\\%
    \texttt{\ldots{} \ph{4 more exemplars} \ldots}\\%
    \texttt{Passage: \ph{English passage}}\\%
    \texttt{Question: \ph{question}}\\%
    \texttt{A) \ph{option} B) \ph{option}}\\%
    \texttt{Answer:}\\[0.8mm]%
    \rd{\texttt{5-shot $\cdot$ English only}}%
  }};
  \node[tab] at (b2.north) {Falcon2 report $\cdot$ 5-shot $\cdot$ English};
  \node[bar, below=1.2mm of b2] (bb2) {79.42};
  \node[foot, anchor=north west] at ($(bb2.south west)+(0,-2mm)$)
    {One benchmark label $\cdot$ two dimensions differ (n-shot, language scope). Falcon2's own 0-shot English score = 32.48 $\approx$ Reka's 32.80 $\Rightarrow$ n-shot, not language scope, drives the gap.};
}

\newcommand{\colBBH}[1]{%
  \node[head, anchor=north] (h3) at (#1,0) {BBH $\cdot$ Gemma-2-9B $\cdot$ \S5.3};
  \node[sub, anchor=north] (s3) at (h3.south)
    {Four sources $\cdot$ two score clusters $\cdot$ two protocols};
  \node[panel, anchor=north] (a3) at (#1,\panelTopY) {\parbox[t][\panelAh][t]{\panelw}{%
    \slab{Instruction}\texttt{\ph{lm-eval BBH protocol, per OLv2 documentation}}\\[1.2mm]%
    \slab{Prompt}%
    \texttt{Q: Which statement is logically false?}\\%
    \texttt{Given: all mammals breathe air; whales are mammals.}\\%
    \texttt{(A) Whales breathe air. (B) Whales swim.}\\%
    \texttt{(C) Whales are reptiles. (D) Whales have lungs.}\\%
    \texttt{rank: argmax log P(choice | context)}\\[0.8mm]%
    \rd{\texttt{3-shot $\cdot$ log-likelihood ranking}}\\%
    \rd{\texttt{OLv2 = 34.10 = SEA-LION = 34.10 (exact match)}}%
  }};
  \node[tab] at (a3.north) {OLv2 \& SEA-LION $\cdot$ 3-shot $\cdot$ log-lik.};
  \node[bar, below=1.2mm of a3] (ba3) {34.10};
  \node[delta, below=0.8mm of ba3] (d3) {$\downarrow$ $\Delta$ = $+$34.8 pp};
  \node[panel, anchor=north] (b3) at ($(d3.south)+(0,-2.0mm)$) {\parbox[t][\panelBh][t]{\panelw}{%
    \slab{Instruction}\texttt{\ph{CoT generation protocol, Suzgun et al. 2023}}\\[1.2mm]%
    \slab{Prompt}%
    \texttt{Q: Which statement is logically false? Let's think step by step.}\\%
    \texttt{A: All mammals breathe air; whales are mammals, therefore whales breathe air, true. Whales are not reptiles, false. The answer is (C).}\\[0.8mm]%
    \rd{\texttt{Gemma 2 = 68.20 $\cdot$ Gemma 3 = 69.00 $\cdot$ Gemma 3 = 69.40}}%
  }};
  \node[tab] at (b3.north) {Gemma 2 / Gemma 3 reports $\cdot$ CoT};
  \node[bar, below=1.2mm of b3] (bb3) {68.87 (mean)};
  \node[foot, anchor=north west] at ($(bb3.south west)+(0,-2mm)$)
    {Two score clusters $\cdot$ two protocols. OLv2 \& SEA-LION: exact 2-decimal match $\Rightarrow$ shared pipeline, not independent evidence.};
}

\newcommand{\colHellaSwag}[1]{%
  \node[head, anchor=north] (h2) at (#1,0) {HellaSwag $\cdot$ \S5.2};
  \node[sub, anchor=north] (s2) at (h2.south)
    {Gemma-7B $\cdot$ two papers $\cdot$ two protocols};
  \node[panel, anchor=north] (a2) at (#1,\panelTopY) {\parbox[t][\panelAh][t]{\panelw}{%
    \slab{Instruction}\texttt{\ph{canonical reconstruction; prompt not published}}\\[1.2mm]%
    \slab{Prompt}%
    \texttt{Context: She bopped along, but the music was really loud, so she turned it down. Now, how does the next sentence go?}\\%
    \texttt{A) She turned it up more. B) She left the store.}\\%
    \texttt{C) She decreased the volume. D) She plugged her ears.}\\%
    \texttt{Answer: C}\\[0.8mm]%
    \rd{\texttt{free-text generation $\cdot$ 5-shot}}%
  }};
  \node[tab] at (a2.north) {Phi-3 report $\cdot$ 5-shot};
  \node[bar, below=1.2mm of a2] (ba2) {49.80};
  \node[delta, below=0.8mm of ba2] (d2) {$\downarrow$ $\Delta$ = $+$31.4 pp};
  \node[panel, anchor=north] (b2) at ($(d2.south)+(0,-2.0mm)$) {\parbox[t][\panelBh][t]{\panelw}{%
    \slab{Instruction}\texttt{\ph{canonical reconstruction; prompt not published}}\\[1.2mm]%
    \slab{Prompt}%
    \texttt{Context: She bopped along, but the music was really loud, so she turned it down.}\\%
    \texttt{Completion A: She turned it up more.}\\%
    \texttt{Completion B: She left the store.}\\%
    \texttt{Completion C: She decreased the volume.}\\%
    \texttt{Completion D: She plugged her ears.}\\%
    \texttt{rank by log P(completion | context)}\\[0.8mm]%
    \rd{\texttt{log-likelihood ranking $\cdot$ 0-shot}}%
  }};
  \node[tab] at (b2.north) {Gemma report $\cdot$ 0-shot};
  \node[bar, below=1.2mm of b2] (bb2) {81.20};
  \node[foot, anchor=north west] at ($(bb2.south west)+(0,-2mm)$)
    {One benchmark label $\cdot$ two dimensions differ. Scoring mode: generation vs.\ log-likelihood. N-shot: 5 vs.\ 0. Plausible driver: scoring mode (unreported), not n-shot.};
}

\newtcolorbox{promptbox}[1]{%
  enhanced,
  breakable,
  width=\linewidth,
  colback=white,
  colframe=boxborder,
  colbacktitle=titleblue,
  coltitle=black,
  fonttitle=\bfseries\scriptsize,
  title={#1},
  halign title=left,
  boxrule=0.5pt,
  arc=2mm,
  left=4pt,
  right=4pt,
  top=4pt,
  bottom=4pt,
  toptitle=3pt,
  bottomtitle=3pt,
  before skip=12pt,
  after skip=8pt
}

\lstdefinestyle{prompttext}{%
  basicstyle=\scriptsize\ttfamily,
  breaklines=true,
  breakindent=1em,
  breakautoindent=false,
  columns=fullflexible,
  keepspaces=true,
  frame=none,
  aboveskip=2pt, belowskip=2pt,
  literate={—}{{\textemdash}}1,
}
\lstdefinestyle{promptjson}{%
  style=prompttext,
  postbreak=\mbox{\textcolor{footgray}{$\hookrightarrow$}\space},
}

\title{LLM Evaluation Discrepancies and How to Prevent Them}

\newcommand{\uzh}{\dagger}
\newcommand{\bern}{\ddagger}
\newcommand{\zhaw}{\S}
\newcommand{\linkicon}[2][-0.15cm]{\IfFileExists{#2}{\raisebox{#1}{\includegraphics[height=0.5cm]{#2}}~}{}}
\newcommand{\webicon}{\raisebox{-0.15cm}{\begin{tikzpicture}[x=0.25cm, y=0.25cm, line width=0.5pt, color=gray!75!black]
  \draw[rounded corners=1pt] (-1.2,-1) rectangle (1.2,1);
  \draw (-1.2,0.45) -- (1.2,0.45);
  \fill (-0.88,0.72) circle [radius=0.11] (-0.52,0.72) circle [radius=0.11] (-0.16,0.72) circle [radius=0.11];
  \draw (-0.8,0) -- (0.8,0);
  \draw (-0.8,-0.5) -- (0.2,-0.5);
\end{tikzpicture}}~}

\author{
  \textbf{Stylianos Psychias}$^{\,\uzh}$ \hspace{0.6em}
  \textbf{Hanna Hubarava}$^{\,\bern}$ \hspace{0.6em}
  \textbf{Juri Opitz}$^{\,\uzh}$
  \\
  \textbf{Pius von D{\"a}niken}$^{\,\uzh, \zhaw}$ \hspace{0.6em}
  \textbf{Andrianos Michail}$^{\,\uzh}$
  \\ \\
  $^{\uzh\,}$University of Zurich \hspace{1.2em}
  $^{\bern\,}$University of Bern, Department of Clinical Research
  \\ $^{\zhaw\,}$ Zurich University of Applied Sciences
}

\begin{document}
\maketitle
\begin{abstract}
A benchmark score means little without the procedure that produced it. 
Yet as scores are reproduced, republished, and cited across public sources, the procedures behind them are often lost. We harmonize 46{,}559 evaluation records from 12 public sources, covering 7{,}398 models and 1{,}954 benchmarks, and audit what procedural information they retain. The most consequential fields are also among the least documented: no source records the scoring mode as a field, and none of the ten leaderboard interfaces identifies the evaluation harness. This missing information makes score discrepancies across sources difficult to interpret. Only 0.69\% of
model--benchmark pairs are reported by more than one source, and most of those disagree, in some cases by over 30 percentage points, without enough information to explain why. In one such case, a leaderboard ranks fixed answer choices, while the model report scores answers generated with step-by-step reasoning. Both scores are reproducible, but do not measure the same thing. A further issue is that some evaluation reports reuse scores, creating the appearance of independent measurement. Controlled experiments show the influence of deviating protocols: on the math-reasoning benchmark GSM8K, prompt format alone explained 27\% of score variance, whereas sampling temperature accounted for less than 1\%. Based on these gaps, we introduce \textsc{EvalSpec}, a minimum reporting specification of the fields needed to interpret and compare benchmark scores.
\end{abstract}

\vspace{0.4em}
\noindent
\begin{minipage}{\columnwidth}
\centering
\linkicon[-0.1cm]{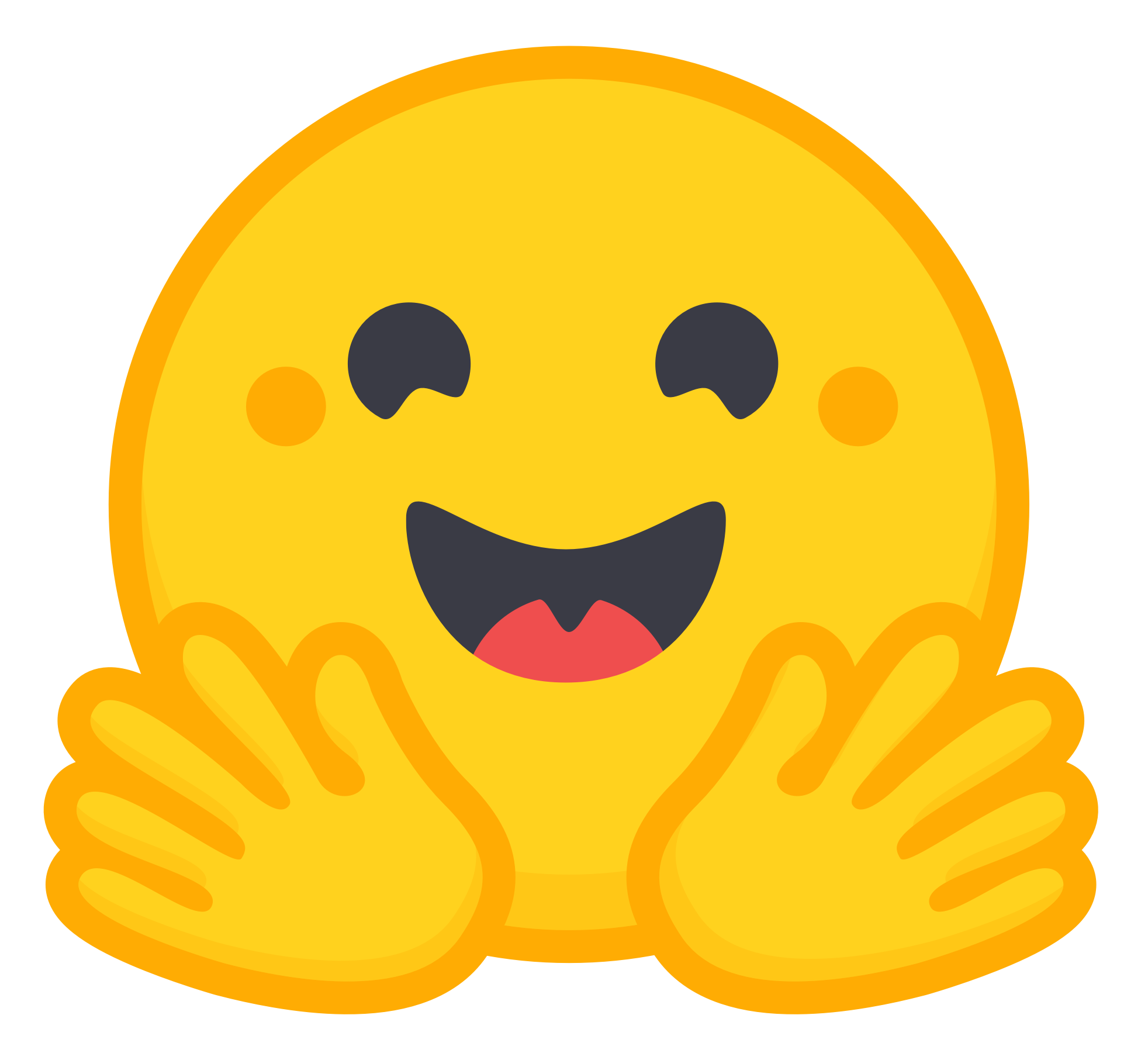}%
\href{https://huggingface.co/datasets/Psychias/EvalSpec_Dataset}{\textcolor{gray}{Data}} \quad
\linkicon{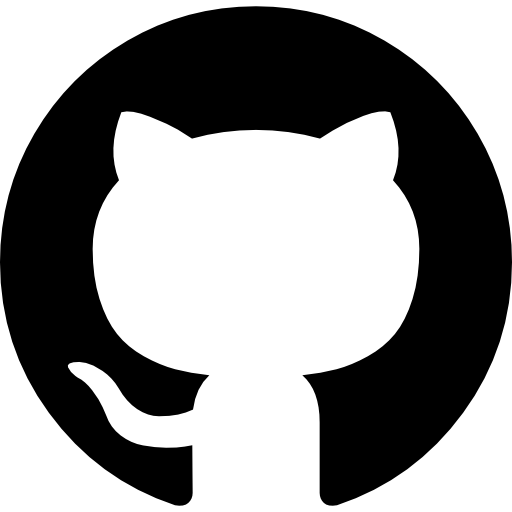}%
\href{https://github.com/psychias/EvalSpec}{\textcolor{gray}{Code}} \quad
\webicon%
\href{https://psychias.github.io/EvalSpec/}{\textcolor{gray}{Website}}
\end{minipage}
\vspace{0.6em}

\section{Introduction}
\label{sec:introduction}

\begin{figure*}[t]
\centering
\usetikzlibrary{arrows.meta,decorations.pathreplacing}
\definecolor{chipfill}{RGB}{226,240,226}
\definecolor{chiptext}{RGB}{31,84,45}
\definecolor{outtext}{RGB}{56,118,29}
\definecolor{ribcol}{RGB}{200,200,200}
\definecolor{f1red}{RGB}{190,30,30}
\definecolor{f1gray}{RGB}{120,120,120}
\scalebox{1.00}{%
\begin{tikzpicture}[
  hdr/.style={font=\bfseries\footnotesize, align=center},
  chip/.style={fill=chipfill, rounded corners=0.5mm, text=chiptext, font=\tiny,
    inner xsep=1.2mm, inner ysep=0.9mm, align=center, minimum height=4mm},
  mlab/.style={font=\tiny, text=outtext!70!black, align=center},
  rib/.style={ribcol, line width=3.2pt, line cap=round, line join=round},
  outv/.style={font=\bfseries\small, text=outtext, align=center},
]

\def\ya{-1.05} \def\yb{-2.35} \def\yc{-3.55}

\node[hdr] at (1.5,0.05)  {Model $\times$ benchmark};
\node[hdr] at (4.5,0.05)  {Scoring mode};
\node[hdr] at (7.5,0.05)  {Harness};
\node[hdr] at (9.9,0.05)  {n-shot};
\node[hdr] at (12.3,0.05) {Score shown};
\node[hdr] at (14.9,0.05) {Published};

\draw[rib] (2.5,\ya) to[out=0,in=180] (3.5,\ya);
\draw[rib] (5.5,\ya) to[out=0,in=180] (6.4,\ya);
\draw[rib] (8.6,\ya) to[out=0,in=180] (9.35,\ya);
\draw[rib] (10.45,\ya) to[out=0,in=180] (11.3,\ya);
\draw[rib] (13.3,\ya) to[out=0,in=180] (14.3,\ya);
\draw[rib] (2.5,\ya) to[out=0,in=180] (3.5,\yb);
\draw[rib] (5.5,\yb) to[out=0,in=180] (6.4,\yb);
\draw[rib] (8.6,\yb) to[out=0,in=180] (9.35,\ya);
\draw[rib] (10.45,\ya) to[out=0,in=180] (11.3,\yb);
\draw[rib] (13.3,\yb) to[out=0,in=180] (14.3,\yb);
\draw[rib] (5.5,\yb) to[out=0,in=180] (6.4,\yb);
\draw[rib] (8.6,\yb) to[out=0,in=180] (9.35,\yc);
\draw[rib] (10.45,\yc) to[out=0,in=180] (11.3,\yb);
\draw[rib] (13.3,\yb) to[out=0,in=180] (14.3,\yc);

\node[chip, text width=1.5cm] at (1.5,\ya) {gemma-2-9b\\$\times$ BBH};

\node[mlab] at (4.5,\ya+0.42) {OLv2};
\node[chip, text width=1.6cm] at (4.5,\ya) {log-likelihood};
\node[mlab] at (4.5,\yb+0.42) {the model's reports};
\node[chip, text width=1.6cm] at (4.5,\yb) {CoT generation};

\node[chip, text width=1.7cm] at (7.5,\ya) {lm-eval, OLv2 fork};
\node[chip, text width=1.7cm] at (7.5,\yb) {the model's own pipeline};

\node[chip, text width=0.75cm] at (9.9,\ya) {3-shot};
\node[chip, text width=0.75cm] at (9.9,\yb) {3-shot};
\node[chip, text width=0.75cm] at (9.9,\yc) {0-shot};

\node[chip, text width=1.6cm] at (12.3,\ya) {leaderboard-normalized};
\node[chip, text width=1.6cm] at (12.3,\yb) {raw};

\node[outv] at (14.9,\ya) {34.10};
\node[outv] at (14.9,\yb) {68.20};
\node[outv] at (14.9,\yc) {69.00};

\draw[decorate, decoration={brace, amplitude=3pt, mirror}, f1red, line width=0.5pt]
  (3.3,-4.15) -- (11.3,-4.15);
\node[font=\bfseries\scriptsize, text=f1red, anchor=north] at (7.3,-4.35)
  {no source records this as a field};
\draw[decorate, decoration={brace, amplitude=3pt, mirror}, outtext, line width=0.5pt]
  (14.1,-4.15) -- (15.7,-4.15);
\node[font=\bfseries\scriptsize, text=outtext, anchor=north] at (14.9,-4.35) {all you see};

\draw[-{Stealth[length=2mm]}, f1red, line width=0.7pt, dashed,
      dash pattern=on 1.2mm off 0.8mm] (14.3,-5.3) -- (3.3,-5.3);
\node[font=\bfseries\scriptsize, text=f1red, anchor=south] at (8.8,-5.25)
  {34.10 vs.\ 68.20 is a 34.1 pp gap, and no field recovers which path produced it};
\end{tikzpicture}%
}
\caption{One cell, two protocols, an uninterpretable gap. Gemma-2-9B on BBH
is published as $34.10$ by OLv2 (3-shot log-likelihood, leaderboard-normalized)
and as $68.20/69.00$ by the Gemma~2 and Gemma~3 reports (CoT generation, raw
scale). Neither the scoring mode nor the harness is recorded, so the gap is untraceable.}
\label{fig:teaser}
\end{figure*}
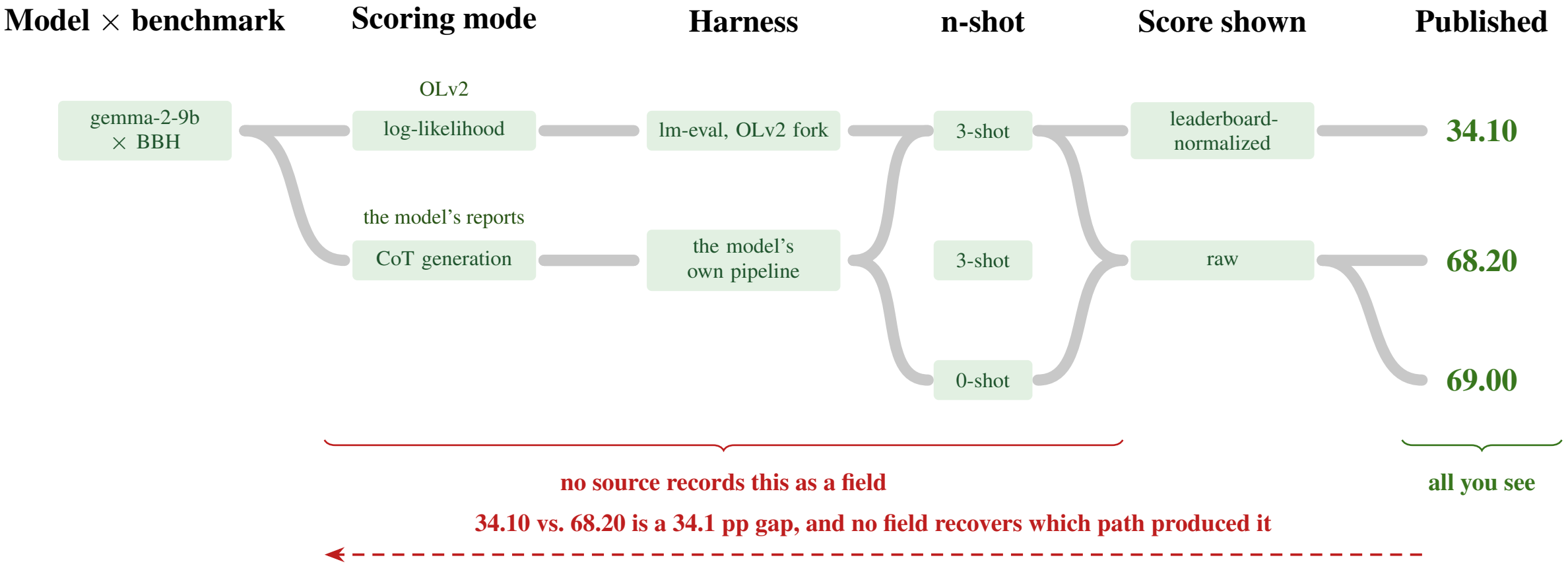

Benchmark scores influence model adoption, research priorities,
and scientific claims, with implications extending to procurement and policy. Their value depends on the comparability of the results reported under the same benchmark name. Yet scores can vary substantially with the evaluation software, the prompt format, and the way answers are extracted from model output \citep{Alzahrani2024, Biderman2024}. As results move beyond the original study into leaderboards and comparative summaries, these evaluation details are often lost, resulting in scores detached from the procedures that generated them.

Figure~\ref{fig:teaser} provides a concrete example: the Open LLM Leaderboard v2 (OLv2;
\citealp{openllmv2about}) lists Gemma-2-9B at 34.10 on BIG-Bench Hard (BBH;
\citealp{suzgun2023}), whereas the Gemma~2 technical report \citep{gemma2report} lists 68.20. The scores are 34.1 percentage points (pp) apart, yet neither record contains a field that would explain the gap. 
OLv2 ranks fixed answer choices by
log-likelihood and rescales the resulting score, whereas the technical report scores answers generated with chain-of-thought (CoT) reasoning. Re-running the leaderboard's configuration reproduces its raw
score to within 0.11\,pp (\S\ref{sec:bbh}); the discrepancy is not a reproducibility failure. Both scores are reproducible under their respective procedures, but they cannot be meaningfully compared.

To assess how widespread the problem is, we harmonize 46{,}559 evaluation records from 12
public sources and audit their evaluation metadata
(\S\ref{sec:materials}). No source records the scoring mode (whether an answer was ranked by likelihood, generated and parsed, judged, or executed), and none of the ten leaderboard interfaces identifies the evaluation
harness. Only 0.69\% of model--benchmark pairs appear in more than one source, and 58\% of those differ by more than 5\,pp. For 98\% of the disagreements above 1\,pp, the harness is unknown, so their cause cannot be traced from the records (\S\ref{sec:prevalence}).

Not every evaluation choice matters equally. On GSM8K \citep{Cobbe2021TrainingVT}, prompt format
explains 27\% of score variance,
largely because generated reasoning can omit the
delimiter expected by the answer parser, whereas temperature accounts for less than 1\% (\S\ref{sec:factorial}). Our case studies
(\S\ref{sec:cases}) trace divergences to three mechanisms: undocumented
differences in benchmark implementation, one benchmark name covering several
legitimate protocols, and reused scores passing as independent agreement.
These findings suggest that comparability depends on a small set of consequential but rarely reported fields.

Although missing metadata can sometimes be recovered from documentation, reconstructing evaluation procedures is difficult at scale. We introduce \textsc{EvalSpec}, a conformance profile that extends the Every Eval Ever (EEE) schema \citep{evaleval2026everyevalever} and specifies the minimum fields needed to interpret and compare benchmark scores (\S\ref{sec:evalspec}). Public records in our audit often omit these fields, even though they can be captured during evaluation. 
We release \textsc{EvalSpec} under the MIT license, together with the harmonized dataset, the extraction and analysis pipeline, and the experiment records.

\section{Related Work}
\label{sec:related}

\subsection{Evaluation Variability}

One line of work reviews whether benchmarks measure the constructs that their names imply \citep{Bean2025}. A second line shows that LLM benchmark scores are highly sensitive to choices often treated as implementation details and omitted from evaluation metadata. Evaluation harnesses \citep{Alzahrani2024}, prompt formats, tokenization, decoding configurations \citep{Biderman2024}, and output constraints \citep{Tam2024} can affect scores and even alter model rankings \citep{Mizrahi2024}. Further variation arises from model aliases and evaluator expectations \citep{Singh2025}, as well as from data contamination and other questionable evaluation practices \citep{Sainz2023, Leech2024}. In judge-based evaluations, reliability also depends on the choice and configuration of the judge model \citep{Chehbouni2025}.

These concerns build upon a broader literature on reproducibility in machine learning and NLP. Prior reviews identify incomplete reporting of experimental settings as a barrier to reproducing and comparing results \citep{Gundersen2018reproducibility,Belz2021systematic,pineau2021reproducibility}. Recent studies examine specific sources of uncertainty, including prompt variation \citep{Mizrahi2024} and variability across random seeds and repeated runs \citep{Miller2024errorbars}. Our work instead asks whether public evaluation records document these choices well enough to explain cross-source score differences.

\subsection{Evaluation Documentation}

Structured documentation was developed for models and datasets through Model Cards \citep{Mitchell2019} and Datasheets for Datasets \citep{Gebru2021}. This approach was later extended to benchmarks and
evaluations, including BenchmarkCards \citep{Sokol2025}, EvalCards
\citep{Dhar2025}, Evaluation Cards \citep{ghosh2026evalcards}, and Eval Factsheets
\citep{Bordes2025}. These proposals broaden the information associated with an evaluation and provide useful guidance for documenting its design, intended use,
and limitations. However, they primarily function as documentation \textit{frameworks} rather than as a minimal, machine-checkable interchange format for individual evaluation results collected from heterogeneous sources.

Evaluation frameworks and platforms address complementary parts of the problem.
HELM \citep{liang2023helm} conducts evaluations under a standardized framework and records detailed execution metadata. The EleutherAI LM Evaluation
Harness \citep{gao2024lmevalharness}, LightEval \citep{lighteval}, and OpenCompass \citep{OpenCompass2023} similarly standardize evaluation execution
and expose different subsets of task, model, and configuration metadata. Other systems focus on evaluation
execution, monitoring, result management, or benchmark security
\citep{lee2025hret, peng2026dep}. These systems can provide rich
metadata for evaluations performed within their own infrastructure, but they do not establish a shared reporting format that would consistently expose the same
procedure-level fields for every score reported across platforms, leaderboards, and individual model publications.

Dataset-oriented standards address another part of the evaluation record. Croissant \citep{akhtar2024croissant} provides a machine-readable format for describing datasets and their resources, while Croissant Tasks \citep{CroissantTasks2026} extends structured
description to benchmark tasks. Such standards can
identify benchmark artifacts and task structure, but are not intended to capture the full execution configuration that produced a model score. 

\subsection{The EEE Schema}
\label{sec:eee}
Our work inherits and extends the Every Eval Ever schema
\citep[EEE,][]{evaleval2026everyevalever}. EEE represents a model's result on a benchmark
together with information about its source and evaluation library, providing a common
interchange structure for results collected from different locations. This structure
makes conflicting measurements and missing metadata explicit instead of silently
collapsing them into a single score. 
Our released records use EEE v0.2.1 with eight additional fields covering
evaluation protocol, model identity, and dataset details
(App.~\ref{app:evalspec}); we refer to this as the extended EEE schema throughout.
The protocol fields are those whose coverage is audited in \S\ref{sec:coverage-results}; filled record pairs for the case studies of \S\ref{sec:cases} are shown in App.~\ref{app:eee-caserecords}.

Our contribution beyond this schema is empirical: we audit what
public evaluation records contain and relate the observed gaps to
cross-source score discrepancies (\S\ref{sec:results}). From that audit we derive
\textsc{EvalSpec} (\S\ref{sec:evalspec}), which turns the documented gaps into
reporting requirements within EEE.

\section{How Public Records Report Evaluations}
\label{sec:materials}
\label{sec:results}

A score is interpretable only if its record documents how it was produced. We harmonize results from leaderboards, comparative summaries, and model publications, and assess what procedural metadata their records retain or let us recover.

\subsection{Corpus Construction} 
\label{sec:corpus-construction}
An evaluation record comprises one score reported by one source for one model--benchmark pair. Each record contains the source, model, benchmark, metric, and score, plus any available execution metadata, such as evaluation harness, shot count, prompt template, temperature, decoding strategy, or scoring mode. We
represented records using our extended EEE schema (\S\ref{sec:eee}), normalizing model and benchmark identifiers while retaining their
original labels. Each metadata value carries one of five provenance tags:
\emph{source-reported} (stated by the producer), \emph{API-exposed} (returned by the
source's interface), \emph{documentation-inferred} (established from platform
documentation), \emph{pipeline-default} (filled by our pipeline where the source is
silent), and \emph{LLM-extracted} (read from a publication). This distinction is essential because a populated field may have been inferred or supplied by our pipeline rather than reported by the source.

\begin{table}[t]
\centering
\small
\setlength{\tabcolsep}{4pt}%
\resizebox{\columnwidth}{!}{%
\begin{tabular}{lrrr}
\toprule
Source & Records & Models & Benchmarks \\
\midrule
Open LLM Leaderboard v2 & 26{,}790 & 4{,}465 & 6 \\
AlpacaEval 2 & 446 & 223 & 2 \\
BFCL & 327 & 109 & 3 \\
BigCodeBench & 280 & 156 & 2 \\
Chatbot Arena & 218 & 218 & 1 \\
EvalPlus & 214 & 125 & 2 \\
HF Model Card & 207 & 11 & 156 \\
WildBench & 122 & 61 & 2 \\
SWE-bench & 117 & 117 & 1 \\
MT-Bench & 34 & 34 & 1 \\
\midrule
\textit{Leaderboard subtotal} & \textit{28{,}755} & \textit{5{,}301} & \textit{174} \\
\midrule
arXiv papers (LLM extraction) & 17{,}228 & 1{,}726 & 1{,}806 \\
Papers With Code & 576 & 383 & 16 \\
\midrule
\textbf{Total} & \textbf{46{,}559} & \textbf{7{,}398} & \textbf{1{,}954} \\
\bottomrule
\end{tabular}%
}
\caption{Per-source record, model, and benchmark counts. The leaderboard
subtotal defines the 10-source subset used for metadata coverage analysis.
Model and benchmark totals are lower than the column sums because some models and benchmarks appear in more than one source.}
\label{tab:sources}
\end{table}

We collected 46{,}559 records from 12 sources, covering 7{,}398 models and
1{,}954 benchmarks (Table~\ref{tab:sources}). Ten were leaderboards or
structured repositories: Open LLM Leaderboard~v2 \citep{openllmv2about, myrzakhan2024openllmleaderboardmultichoiceopenstylequestions},
AlpacaEval~2 \citep{dubois2024alpacaeval}, BFCL \citep{patil2025bfcl},
BigCodeBench \citep{zhuo2024bigcodebench}, Chatbot Arena \citep{chiang2024arena},
EvalPlus \citep{liu2023evalplus}, Hugging Face model cards
\citep{hfmodelcards}, WildBench \citep{lin2024wildbench}, SWE-bench
\citep{jimenez2024swebench}, and MT-Bench \citep{zheng2023mtbench}. 
Protocol-level metadata was attached from documentation when it could be established for the platform or task. Hugging Face model card results were parsed from \texttt{model-index} metadata.

Leaderboards alone did not support discrepancy analysis (\S\ref{sec:prevalence}, \S\ref{sec:cases}), as few normalized model--benchmark pairs appeared in multiple leaderboards. We therefore collected 100 arXiv model papers and technical reports published between 2022 and 2026 that contain original evaluation tables.\footnote{We selected the papers manually by prominence and publication year, keeping only those with at least one extractable benchmark score. We favored prominent recent releases because their scores are more likely to reappear in leaderboards, surveys, and model comparisons.} While scores often appear in tables, procedural details such as the harness or temperature usually appear in prose, if at all. Using Claude Haiku~4.5,\footnote{Accessed through OpenRouter; the exact settings are given in App.~\ref{app:extraction-config}.} we extracted 17{,}228 records and validated the extracted values separately (\S\ref{sec:extraction-validation}).

The remaining 576 records come from Papers With Code \citep{paperswithcode}. We parsed these from result tables using regular expressions. They contain the model, benchmark, and score, with no procedural metadata.

\subsection{Extraction Validation} \label{sec:extraction-validation}

\paragraph{Score extraction}
We manually compared 2{,}027 extracted (model, benchmark,
score) triples against the source tables in ten papers.
Of these, 1{,}977 matched, yielding 97.5\% precision. The 50 non-matches comprised 35 duplicated base/chat variants, one mislabeled duplicate, and 14 incorrect values. Excluding the duplicated and mislabeled cases, precision was 99.3\%. Overall recall was 81.4\%, ranging from 52\% to 100\% across papers; most omissions occurred in secondary tables and in rows for baseline (comparison) models. Table~\ref{tab:score-ann-app} (App.~\ref{app:audit}) provides the full breakdown.

\paragraph{Harness extraction}
We audited harness extraction on ten papers (App.~\ref{app:harness}): five name an evaluation harness (\textsc{with-harness}, 817 audit rows) and five never do (\textsc{without-harness}, 869 rows). Name variants of the same library were counted as equivalent, whereas separately released forks required a verbatim match. A row was scored as correct if the extractor returned the harness that the paper attributes to that (model, benchmark) cell, or \texttt{unknown} where the paper attributes none.
In the \textsc{with-harness} pool, 368 rows are attributable and 449 are not. The extractor named the harness correctly on 263 of the 368 (71.5\%) and never named one incorrectly; the other 105 were missed and returned as \texttt{unknown}. It also abstained correctly on all 449 non-attributable rows. In the \textsc{without-harness} pool, every row requires abstention, and the extractor abstained on all 869.

\paragraph{Metadata extraction} \label{sec:metadata-extraction-results}
Finally, we audited all 6{,}093 populated metadata values in six papers disjoint
from the previous samples \citep{lozhkov2024starcoder2, deepseekai2024deepseekcoderv2,
mishra2024granite, gemmateam2025gemma3, qwenteam2025qwen3, mehta2024openelm}. Gemini 3.5 Flash \citep{geminiflash2026} independently re-read each paper and classified each value as
matching, contradicting, or unstated. Because the comparison used another model
rather than human annotation, we report inter-extractor agreement rather than precision. Agreement on values the papers state was 98.7\% for shot
count (1{,}308/1{,}325), 100\% for temperature (442/442), 85.9\% for prompt template
(431/502), and 97.9\% for decoding strategy (1{,}221/1{,}247), or 96.8\% overall
(3{,}402/3{,}516). Of the 6{,}093 audited values, 3{,}516 are stated in the papers; the remaining 2{,}577 (42.3\%) are not stated and therefore reflect pipeline defaults or extractor guesses. The \emph{LLM-extracted} tag thus marks a value as paper-derived but does not guarantee that the paper states it. Per-paper results are given in Table~\ref{tab:metadata-audit-app} (App.~\ref{app:harness}); the per-row verdicts are released with the annotation sets.

\subsection{Metadata Analysis}
\label{sec:coverage-and-discrepancies}

These audits support analyzing the automatically collected records at corpus scale: extracted scores are precise (97.5\%), no harness attribution in the audited sample was invented, and provenance tags mark the values supplied by documentation or defaults. Recall is lower (81.4\% for scores and 71.5\% for attributable harness rows), so a missing value in a paper-derived record can also be an extraction miss.

\begin{figure}[t]

\centering
\includegraphics[width=0.98\linewidth]{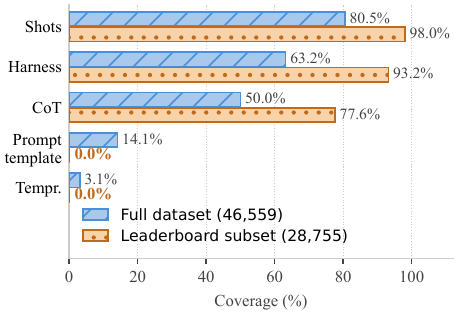}
\caption{Coverage of five evaluation-configuration fields. The 93.2\% harness figure is documentation-inferred, not source-reported (\S\ref{sec:corpus-construction}). Exact values are given in Table~\ref{tab:coverage-app}
(App.~\ref{app:coverage}).}
\label{fig:coverage}
\end{figure}

\paragraph{Evaluation procedures are omitted}
\label{sec:coverage-results}
The metadata most important for interpreting a score is also among the least available. Across the full corpus, coverage ranges from 80.5\% for shot count down to 3.1\% for temperature (Figure~\ref{fig:coverage}). A field counts as populated if it holds a non-\texttt{unknown} value under any of the five provenance tags (\S\ref{sec:corpus-construction}). Coverage therefore includes inferred and defaulted values and describes what our corpus contains, not what the sources themselves report. App.~\ref{app:olv2-api} shows a raw OLv2 API record for comparison.

Among leaderboard records (the 10-source subset of Table~\ref{tab:sources}), shot count and CoT status are populated mostly from fixed platform protocols, whereas prompt template and temperature are entirely absent. Harness coverage appears to reach 93.2\%, but that figure comes entirely from assigning \texttt{lm\_eval} to OLv2 records on the basis of documentation. None of the ten APIs exposes a harness field, making strict harness coverage 0\%. The CoT status of OLv2 records is assigned in the same way, from the task type the platform documents, and no API exposes it either. Outside OLv2, only the protocol-fixed shot count survives (App.~\ref{app:coverage}). 

\paragraph{Cross-source verification is rare}
\label{sec:prevalence}
We next consider \emph{colliding records}: normalized
model--benchmark pairs reported by multiple sources, with base and instruction-tuned
checkpoints kept distinct. 
Across all 12 sources, including arXiv and Papers With Code, the 46{,}559 records correspond to 41{,}999 distinct model--benchmark pairs, of which only 291 (0.69\%) occur in at least two sources. Cross-source comparison points are therefore scarce.
Among these 291 collisions, 214 (74\%) differ by more than 1\,pp
and 169 (58\%) by more than 5\,pp. Some gaps exceed 30\,pp; we
trace several of them in \S\ref{sec:cases}. 

The harness is unknown for 98\% of the 214 disagreements above 1\,pp, and no source records the
scoring mode. The direction of the gaps is nevertheless consistent:
OLv2 scores are lower than those reported by other sources (model papers in all but four cases) in 37 of 42 BBH comparisons (median gap 25.6\,pp) and in 19 of 24 MMLU-Pro \citep{wang2024mmlupro} comparisons (median gap 8.0\,pp; App.~\ref{app:olv2-direction}).
However, because each comparison contrasts OLv2 with results that other sources selected to report, these gaps reflect heterogeneous protocols and reporting choices rather than a clean effect size.

\section{Impact of Evaluation Choices}
\label{sec:factorial}

A missing field matters only insofar as it conceals a consequential choice. We therefore measured how individual configuration choices affect a score while holding the model and the benchmark fixed.

We varied three factors that public records document unevenly: prompt format, sampling temperature, and shot count. We evaluated four
instruction-tuned models (Qwen2.5-7B and Qwen2.5-14B, \citealp{qwenteam2024qwen25}; Llama-3.1-8B, \citealp{grattafiori2024llama3}; Mistral-7B-v0.3, \citealp{jiang2023mistral7b}) on GSM8K~\citep{Cobbe2021TrainingVT}, BBH~\citep{suzgun2023}, and MMLU~\citep{hendrycks2021mmlu}, using 200-item subsets. GSM8K and BBH received the full grid of three prompt formats, two temperatures, two shot counts, and three random seeds (144 runs each); MMLU used a single temperature and seed (24 runs), for 312 evaluations in total.
On three-shot BBH, prompt format explained 15.6\% of score variance ($F=6.40$, $p=0.003$) and temperature 2.7\% ($p=0.17$), the same ordering as on GSM8K; zero-shot BBH scores were near 0. Prompt
templates appear in App.~\ref{app:prompts}, and samples,
configurations, and results in App.~\ref{app:experiments}. The pipeline
stores an \textsc{EvalSpec} record for each run
(Figure~\ref{fig:hook-output}, App.~\ref{app:evalspec}).

\begin{figure}[t]
\centering
\includegraphics[width=0.98\linewidth]{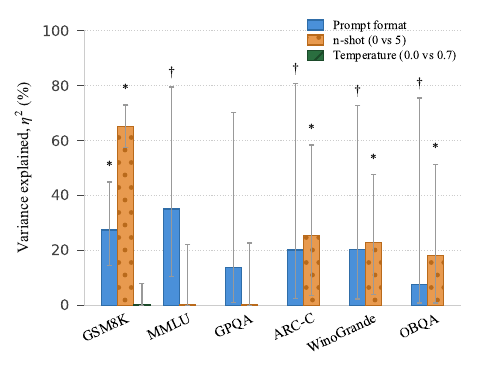}
\caption{Share of score variance explained by each factor in the
controlled factorial grid (one-way $\eta^2$; five-shot stratum for prompt
format and temperature, pooled zero- vs.\ five-shot for shot count), with
bootstrap 95\% confidence intervals. Markers: significant in the
between-groups (*) and repeated-measures (\dag) ANOVAs
(\S\ref{sec:factorial}). Among the benchmarks shown, temperature was varied only for GSM8K.}
\label{fig:factorial-eta}
\end{figure}

\begin{figure}[t]
\centering
\includegraphics[width=0.96\linewidth]{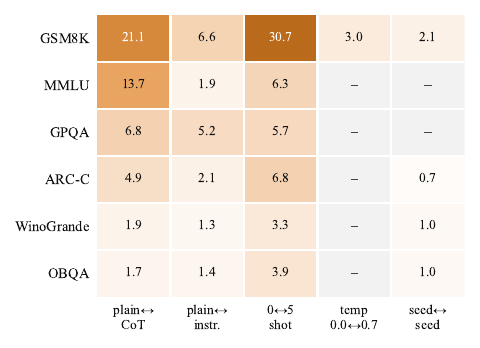}
\caption{Mean absolute score change (pp) when exactly one configuration
factor differs and all others are held fixed. The seed column gives the
run-to-run noise floor; gray cells mark factors not varied in that arm.}
\label{fig:factorial-mismatch}
\end{figure}

For five-shot GSM8K, we tested prompt-format and temperature effects with separate one-way ANOVAs and report $\eta^2$; for the log-likelihood benchmarks, prompt format was a within-subject factor, tested with a repeated-measures ANOVA and confirmed by Friedman tests. Further controls isolate answer parsing, scoring mode, harness version, judge model, and temperature (App.~\ref{app:experiments}).
Figures~\ref{fig:factorial-eta} and \ref{fig:factorial-mismatch} show the results.

\paragraph{Prompt format and answer parsing}
\label{sec:gsm8k}
On five-shot GSM8K, prompt format explained approximately 27\% of score variance
($F=13.0$, $p<0.001$; bootstrap 95\% CI [14.4\%, 44.9\%]). The effect does not reflect weaker reasoning under one
format. For Qwen2.5-14B at temperature~0, accuracy was 58.5\% with the plain prompt and 57.0\% with the instruction prompt, but 2.5\% with the CoT prompt: the responses often contained correct solutions but omitted the delimiter that the answer parser expects, so they were scored as incorrect (Figure~\ref{fig:case1-parser}, App.~\ref{app:exp-e1}).

A full-test-set replication on the \texttt{hf} backend instead of vLLM (App.~\ref{app:exp-grid}) reproduced the same model-specific pattern. From plain to CoT prompting, the two Qwen2.5 models fell from 37.0\% to 7.0\% and from 38.2\% to 0.1\%, while Mistral-7B-v0.3 stayed flat across the three formats (38.4\%, 41.0\%, and 40.4\%). The pooled three-model test was underpowered ($\eta^2\approx37.8\%$, $F(2,6)=1.83$), and a second \texttt{hf} run reversed the Qwen2.5-7B ordering (App.~\ref{app:exp-grid}).

Prompt format also affected ARC-Challenge \citep{clark2018arc}, WinoGrande
\citep{sakaguchi2020winogrande}, MMLU, and OpenBookQA \citep{mihaylov2018openbookqa} (all
$p\le0.01$; Friedman $p\le0.03$). The plain--CoT difference is below 5\,pp on three of them (Figure~\ref{fig:factorial-mismatch}) but reaches 13.7\,pp on MMLU.
Differences were not significant on GPQA \citep{rein2023gpqa} ($F(2,12)=1.98$, $p=0.18$),
where scores stayed near chance. In a matched MMLU control, log-likelihood and generation scoring differed by at most 0.21\,pp
(App.~\ref{app:exp-e2}), so scoring mode alone does not produce large gaps on this benchmark. Format effects are
largest where the output must pass through a format-sensitive parser.

\paragraph{Temperature}
Temperature explained less than 1\% of GSM8K score variance in the main grid. In a separate panel
at temperatures 0.0, 0.7, and 1.0 (App.~\ref{app:exp-temp}), it explained 2.2\% of
GSM8K accuracy variance and 0.66\% of MT-Bench judged-score variance, the latter
corresponding to a spread of 0.05 between mean ratings on a ten-point scale.

\paragraph{Shot count}
Shot-count effects were benchmark-dependent. On MMLU, shot count had no detectable effect on the pooled mean: zero- and five-shot scores averaged 60.17\% and 61.16\% ($\eta^2\approx0.1\%$, $F=0.03$, $p=0.87$). On GSM8K, every zero-shot run scored 0.0: without few-shot exemplars, the models did not emit the \texttt{\#\#\#\#} delimiter that the answer parser requires (App.~\ref{app:exp-grid}). The apparent shot-count effect on GSM8K ($\eta^2\approx65\%$) is therefore a parser-compatibility effect and not a change in capability.

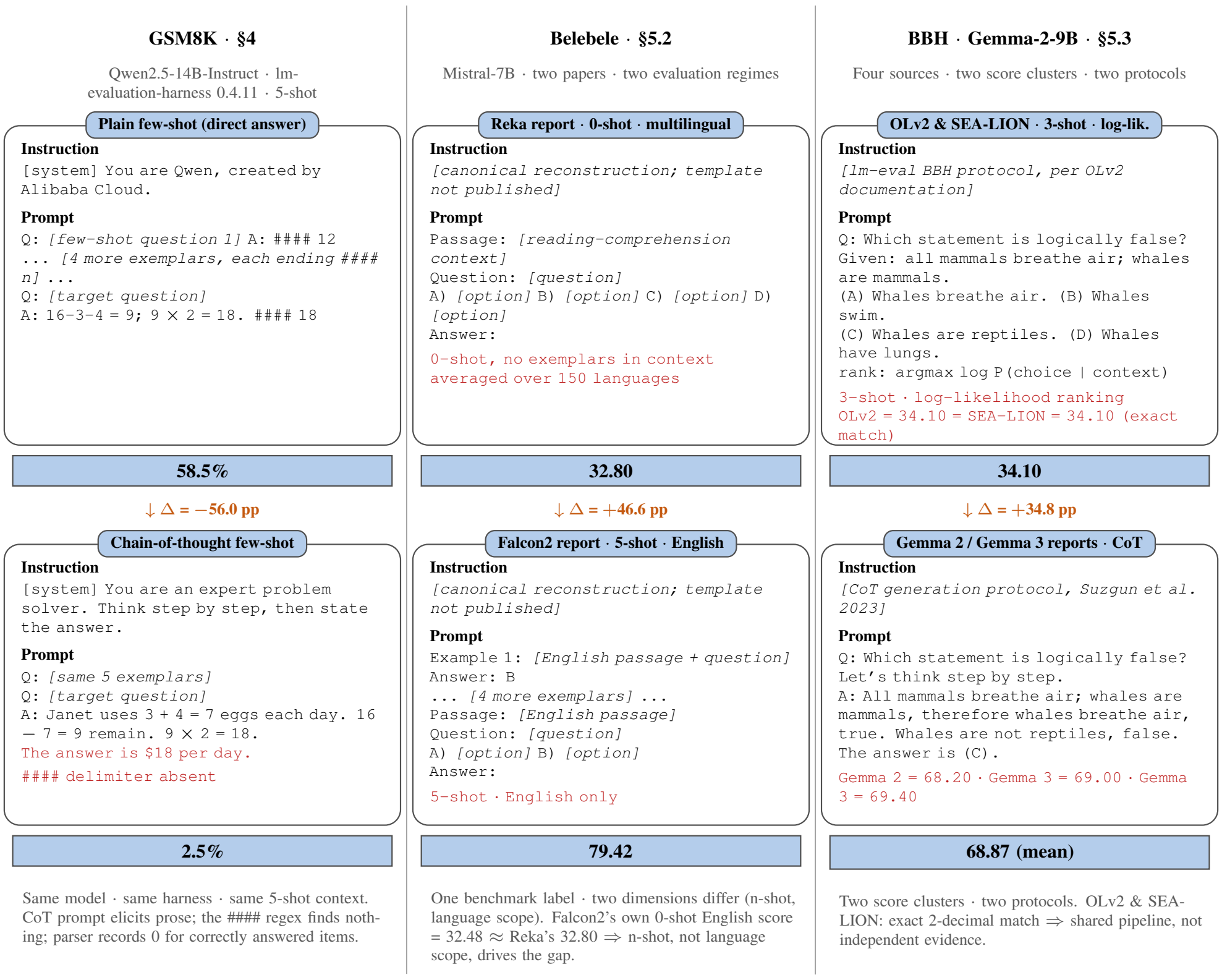
\begin{figure*}[t]\centering
\setlength{\abovecaptionskip}{4pt}
\setlength{\belowcaptionskip}{0pt}
\scalebox{0.825}{%
\begin{tikzpicture}
\colGSMK{0}\colBelebele{5.3}\colBBH{10.6}
\coordinate (sepA) at (2.65,0.2);
\coordinate (sepB) at (7.95,0.2);
\draw[footgray!60, line width=0.4pt] (sepA) -- (sepA |- current bounding box.south);
\draw[footgray!60, line width=0.4pt] (sepB) -- (sepB |- current bounding box.south);
\end{tikzpicture}%
}
\caption{Three mechanisms of score incomparability, each shown as two protocol
variants under one benchmark label ($\Delta$ in pp). Left: GSM8K, plain vs.\
CoT (\S\ref{sec:gsm8k}). Centre: Belebele, \citet{team2024reka} vs.\
\citet{malartic2024falcon2} (\S\ref{sec:onenametwo}). Right: BBH, OLv2 and
SEA-LION vs.\ the Gemma reports (\S\ref{sec:sealion}).}
\vspace{-5pt}
\label{fig:casestudies-unified}
\end{figure*}

\section{Case Studies} \label{sec:cases}

Section~\ref{sec:prevalence} identified 291 cross-source collisions, most of them discrepant. We trace a subset of them to their origins by hand and group the cases by mechanism; Figure~\ref{fig:casestudies-unified} gives an overview.

\subsection{Undocumented Scoring and Parsing}
\label{sec:protocol}
\label{sec:bbh}
BBH \citep{suzgun2023} specifies three-shot CoT generation with answer extraction from free-form reasoning. OLv2 instead ranks fixed answer choices by log-likelihood and displays a normalized score \citep{openllmv2about}, while its API records neither scoring mode nor harness. Gemma-7B scores 21.12 on OLv2 but 55.10--59.60 in model papers  (per-source scores in Table~\ref{tab:bbh-app}, App.~\ref{app:casetables}); Gemma-2-2B scores 11.76 versus 40.80 \citep{instella2025}; and MAmmoTH2-7B-Plus \citep{yue2024mammoth2} scores 18.93 versus 63.10. The raw OLv2 values are 43.62, 36.56, and 42.35, so 4--21\,pp of each gap
remain between the raw log-likelihood scores and the CoT scores; the rest is due to OLv2's display normalization, which rescales each
raw score against the benchmark's random baseline (App.~\ref{app:olv2-api}). Re-running OLv2's configuration on Gemma-2-9B reproduced its raw score to within
0.11\,pp (53.88 versus 53.77). The leaderboard score is therefore \emph{reproducible
but not comparable} to the CoT score.

When the same leaderboard replaced its parser for MATH Level~5
\citep{hendrycks2021math} in February 2025, scores rose by 4.66\,pp on average
across 3{,}751 models and by about 90\,pp in extreme cases
(App.~\ref{app:math}). The records carry neither an evaluation timestamp nor a
parser version, so a given score cannot be assigned to the parser that produced it.

\subsection{Different Specifications Under One Benchmark Name}
\label{sec:onenametwo}
\label{sec:hellaswag}

A benchmark name can cover several legitimate protocols. When it does, a difference in shot count, language coverage, or judge model appears as a difference between models. App.~\ref{app:scoring-ref} lists common scoring modes and variants per benchmark.

On TruthfulQA \citep{lin2022truthfulqa}, Llama-2-Chat-7B \citep{touvron2023llama2}
scores 57.04 under a GPT-3-based judge \citep{brown2020gpt3} and 26.30 under a
fine-tuned Llama-2-7B judge, both with six in-context examples (record pair in
Table~\ref{tab:eee-case-truthfulqa}, App.~\ref{app:eee-caserecords}). A judge change alone measurably shifts scores:
in a controlled MT-Bench experiment with 275 fixed responses and eight judges, the spread between a model's highest and lowest judge mean averaged
1.66 points (maximum 1.80) on a ten-point scale, and the model ranking changed (Friedman $\chi^2(7)=506.7$,
$p<10^{-100}$; Kendall's $W=0.26$; App.~\ref{app:exp-judge}). Without a record of the judge model, the two scores cannot be compared.

\begin{table*}[t]
\centering
\small
\begin{tabularx}{\textwidth}{@{}llX@{}}
\toprule
\textbf{Tier} & \textbf{Field} & \textbf{Description} \\
\midrule
Required & \texttt{model\_id}               & Model identifier \\
         & \texttt{benchmark\_id}           & Benchmark name and release version \\
         & \texttt{benchmark\_variant}      & Sub-task or configuration key \\
         & \texttt{scoring\_mode}           & One of log-likelihood, generation, preference, or execution \\
         & \texttt{harness\_name}           & Software or evaluation framework used to run the benchmark \\
         & \texttt{harness\_version}        & Exact immutable harness version \\
         & \texttt{n\_shot}                 & Number of in-context examples \\
         & \texttt{prompt\_template\_hash}  & SHA-256 of the fully rendered prompt (task template, system instruction, chat template) \\
         & \texttt{evaluation\_timestamp}   & Date and time at which the evaluation was run (ISO~8601) \\
         & \texttt{judge\_model}            & Scorer model (\texttt{null} if not applicable) \\
         & \texttt{answer\_parser\_version}$^{g}$ & Answer-extractor or parser identifier and version \\
         & \texttt{judge\_prompt\_hash}$^{j}$   & SHA-256 of the canonicalized judge prompt and rubric \\
         & \texttt{judge\_score\_rule}$^{j}$    & Procedure for converting the judge response into a score \\
\midrule
Recommended & \texttt{temperature}   & Sampling temperature \\
            & \texttt{top\_p}        & Cumulative-probability threshold for nucleus sampling \\
            & \texttt{random\_seed}  & Random number generator seed \\
            & \texttt{quantization}  & Weight-quantization method used for inference \\
            & \texttt{hardware}      & GPU type and count \\
\midrule
Full & \texttt{provenance\_url}       & Link to raw outputs, logs, or evaluation artifacts \\
     & \texttt{contamination\_check}  & Decontamination method and execution date \\
     & \texttt{compute\_hours}        & Total GPU time, measured in device-hours \\
\bottomrule
\end{tabularx}
\caption{\textsc{EvalSpec} fields by tier: Required for comparability, Recommended for
reproducibility, and Full for audit. $^{g}$Required for generation-scored results only.
$^{j}$Required for judge-scored results only.}
\label{tab:evalspec-fields}
\end{table*}

On Belebele \citep{bandarkar2023belebele}, Mistral-7B \citep{jiang2023mistral7b} scores
32.80 as a zero-shot average over the 150 languages that the Reka report lists \citep{team2024reka} and 79.42 under
a five-shot English-only evaluation \citep{malartic2024falcon2}. The latter study's
zero-shot English score is 32.48, so shot count explains much of the 46.6\,pp gap.
On HellaSwag \citep{zellers2019hellaswag}, Gemma-7B scores 49.80 under a five-shot
evaluation in the Phi-3 report \citep{abdin2024phi3} and 81.20 under the Gemma
report's own zero-shot pipeline \citep{gemmateam2024gemma}. Shot count alone is unlikely to explain 31\,pp,
and neither source reports its scoring mode, so the mechanism responsible cannot be identified
(record pair in Table~\ref{tab:eee-case-hellaswag}, App.~\ref{app:eee-caserecords}).

\subsection{Non-Independent Results}
\label{sec:sealion}
Two sources that report the same number provide independent evidence only if they measured
independently. OLv2 lists Gemma-2-9B on BBH at 34.10, derived from a raw
score of 53.77 under its three-shot log-likelihood configuration
(App.~\ref{app:olv2-api}). SEA-LION \citep{ng2025sealion} reports the same 34.10
and states that its English results are taken from that leaderboard. 
Whether the score was copied or the same deterministic pipeline was re-run, the two values are one
measurement, and the records lack the run ID, evaluation timestamp, harness, and
prompt hash that would distinguish the two cases.

CoT evaluations in the Gemma~2 and Gemma~3 reports \citep{gemma2report, gemmateam2025gemma3} yield 68.20, 69.00, and 69.40, a second cluster 34--35\,pp higher (Table~\ref{tab:sealion-app}, App.~\ref{app:casetables}).

\section{\textsc{EvalSpec}: A Minimum Comparability Specification}
\label{sec:evalspec}

\textsc{EvalSpec} defines the metadata that a reported result must include for a reader
to determine what was measured. Table~\ref{tab:evalspec-fields} lists its
fields in three tiers. The Required tier (\textsc{EvalSpec}-R) contains the protocol dimensions that our audit
and case studies identify as separating evaluation regimes; it establishes a
comparability floor, letting a reader decide whether two scores share a regime
without reconstructing the procedure from scattered mentions in a paper. The
Recommended tier adds what is needed to re-run an evaluation, and the Full tier adds what is
needed to audit it. Judge-scored results require three fields together: the judge
model, its prompt and rubric (\texttt{judge\_prompt\_hash}), and the rule mapping
free-form judge output to a number (\texttt{judge\_score\_rule}); a judge name
alone does not fix the measurement (App.~\ref{app:exp-judge}).

\textsc{EvalSpec} is a conformance profile over the extended EEE schema
(\S\ref{sec:eee}), not a competing format. Most fields name existing EEE paths and declare them mandatory; for example, \texttt{judge\_model} maps to \texttt{metric\_config.llm\_scoring.judges}. Every value carries one of the provenance tags defined in \S\ref{sec:corpus-construction}, distinguishing a field populated by the pipeline from one reported by the source. Only \texttt{scoring\_mode} is added: no EEE
path carries it, leaving it implicit in the metric name at best (\texttt{acc\_norm} vs.\ \texttt{accuracy}; Table~\ref{tab:eee-case-bbh}, App.~\ref{app:eee-caserecords}).
App.~\ref{app:evalspec} gives the field definitions and the
\texttt{scoring\_mode} vocabulary, with a worked example in Table~\ref{tab:evalspec-worked}. Table~\ref{tab:crosswalk} (App.~\ref{app:crosswalk}) maps the Required fields to their equivalents in HELM, LightEval, and OpenCompass. No collected record satisfies the Required tier, because it requires the fields that public sources most often omit.

\subsection{Adoption}

The lowest-cost point of adoption is the evaluation producer. An evaluation harness holds the full configuration in memory when it computes a score, so emitting a record alongside the result requires no additional measurement effort. Large or sensitive artifacts, such as prompt templates, can be recorded as hashes (Figure~\ref{fig:hook-output}). Model developers can publish these records alongside model cards and technical reports. For leaderboards, the scoring contract matters as much as the score: the Required fields should be exposed as API fields rather than left implicit in the platform protocol, and records should retain source and run provenance so that imported results are not counted as independent replications. Even partial adoption allows incompatible protocols to be detected before scores are averaged or ranked.

\section{Discussion}
\label{sec:discussion}

Reproducibility and comparability are distinct. Reproducibility asks
whether re-running an evaluation returns the same result; comparability asks
whether two results were produced under conditions similar enough for their
difference to indicate model performance. A score can have the former without
the latter: OLv2's BBH score for Gemma-2-9B reproduces to within 0.11\,pp (\S\ref{sec:bbh}) yet cannot be compared with a CoT score
reported under the same benchmark name. Our corpus contains both ways in which a naive comparison fails:
identical values that share a pipeline (\S\ref{sec:sealion}) and divergent
values that reflect the protocol rather than the model (\S\ref{sec:onenametwo}).

Incomplete records make these cases difficult to distinguish from genuine agreement or evaluation noise. Noise can be estimated from repeated runs; an unrecorded protocol difference cannot. Where we recovered the mechanism in \S\ref{sec:cases}, it was only because documentation survived outside the record: in a leaderboard's documentation page, a paper's methods section, or a stated source for a reused score. This manual route does not scale to 46{,}559 records.

\section{Conclusions}

A benchmark score is interpretable only alongside the procedure that produced it. Auditing 46{,}559 evaluation records from 12 public sources, we find that this procedure usually cannot be recovered from the records, so differences between models cannot be separated from differences between evaluation procedures. The causes are ordinary (implicit scoring modes, several protocols under one benchmark name, and reused scores presented as independent results), but their effects can be large: changing only the prompt format lowered one model's GSM8K score by 56\,pp
because its output no longer matched the format expected by the answer parser.

\textsc{EvalSpec} defines the minimum fields needed to preserve this context, based on the gaps identified by our audit. Because these fields already exist when a score is computed, adoption requires a reporting convention, not new technical capabilities.

\section*{Limitations}

\paragraph{Metadata coverage} Our coverage estimates do not measure source-reported metadata alone. We count a field as populated whenever it contains a non-\texttt{unknown} value under any of the five provenance tags defined in \S\ref{sec:corpus-construction}, including values inferred from platform documentation or filled by pipeline defaults. The 93.2\% harness coverage in the leaderboard subset, for example, consists entirely of such supplemented
values. At the same time, extraction errors can make reported metadata appear missing. The harness audit identified 105 rows for which a paper assigned one harness to a broader benchmark group but the extractor did not propagate that assignment to the individual records (\S\ref{sec:extraction-validation}). Our estimates may therefore \textit{overstate} metadata availability in leaderboards and \textit{understate} it in papers. Because each audit covers only six to ten papers, it estimates these error rates but does not establish the accuracy of every remaining record.
 
\paragraph{Name normalization} 
Record matching depends on heuristic name normalization. All collision counts in \S\ref{sec:prevalence} and all case studies in \S\ref{sec:cases} rely on this mapping from source-specific model and benchmark names to normalized identifiers (\S\ref{sec:corpus-construction}). Under-merging causes genuine matches to be missed, making the observed 0.69\% cross-source collision rate a lower bound. Over-merging is more consequential: 
if distinct model checkpoints are collapsed into one identifier, their score difference becomes a normalization artifact rather than evidence of variation in evaluation.
These uncertainties affect collision counts and discrepancy shares, although not the controlled experiments. 
More generally, the same missing metadata examined in this paper also limits our ability to reconstruct individual collisions. In the SEA-LION case (\S\ref{sec:sealion}), the absent run and job identifiers prevent us from distinguishing a re-imported result from an independent re-run of the same deterministic pipeline.
 
\paragraph{Representativeness} Our descriptive results are dominated by one source and a small number of diagnostic cases. With OLv2
contributing 93\% of records in the leaderboard subset, aggregate statistics
largely describe one dominant platform. Removing it does not resolve the broader documentation problem: among the remaining sources, none reports the harness, prompt template, temperature, or CoT fields examined here, while only the largely protocol-fixed shot count is commonly available. 
The case studies were selected for their
diagnostic value rather than sampled to estimate the prevalence of particular
mechanisms. The comparison of OLv2 with other sources in \S\ref{sec:prevalence} is likewise confounded by which results the other sources chose to report. Because the fields essential for interpreting collisions are often omitted, we cannot attribute each observed discrepancy to a specific mechanism. A mechanism-level census will become possible only when sufficiently many records expose the fields required by
\textsc{EvalSpec}.
 
\paragraph{Experimental scope} 
The controlled experiments cover a limited set of models, benchmarks, and inference conditions. The main grid evaluates four instruction-tuned models in the 7B--14B size range on English-language benchmarks with subsampled test sets.
For each log-likelihood benchmark, we use the replication unit that its protocol admits
(App.~\ref{app:exp-grid}): few-shot sampling seeds for ARC-Challenge, WinoGrande, and OpenBookQA, and models for
MMLU and GPQA, which are deterministic across seeds. Consequently, each per-benchmark test depends on few independent units, limiting statistical power and generalizability. 
Absolute scores also vary with inference backends (\texttt{hf} vs.\ vLLM), making the backend itself a potentially undocumented configuration choice and preventing the direct transfer of our effect estimates across backends. 
Finally, our temperature result concerns benchmark scores, not the generated outputs themselves. Sampling still changes which text the model produces, so the result does not extend to diversity-sensitive settings such as creativity evaluation or safety probing.
 
\paragraph{\textsc{EvalSpec} validation} 
\textsc{EvalSpec} remains a proposal rather than an empirically validated standard.
None of the records we collected satisfies the Required tier.
Our claim that emitting an \textsc{EvalSpec} record requires no additional measurement follows from the fact that the relevant configuration is available when a harness computes the score (\S\ref{sec:evalspec}); we do not directly measure the implementation
cost. 
The proposal also has two structural limits. First, \textsc{EvalSpec} makes protocols visible, not uniform: scores produced under two documented but different protocols remain incomparable. Second, it applies prospectively and cannot recover the information needed to resolve the historical discrepancies documented here.

\section*{Acknowledgements}
This research was supported by:
\begin{itemize}
    \item \textbf{JO, AM:} Swiss National Science Foundation (SNSF grant 213585) and Luxembourg National Research Fund (FNR grant 17498891) under the \textit{Impresso II} project.
    \item \textbf{JO:} \textit{CREST-AI} project---SNSF grant 245634.
    \item \textbf{PvD:} Swiss National Science Foundation (SNSF grant 200020\_219819) under the \textit{UniVal} project.
\end{itemize}

\bibliography{custom}

\appendix
\renewcommand{\thesection}{A\arabic{section}}
\raggedbottom

\section{Code and Data Availability} \label{app:availability}

The code, reproduction scripts, and saved experiment outputs accompanying
this paper are available in the
\href{https://github.com/psychias/EvalSpec/releases/tag/v1.0.0}{{EvalSpec GitHub release v1.0.0}}.
The evaluation records and the annotations used in the extraction audits are available in the
\href{https://huggingface.co/datasets/Psychias/EvalSpec_Dataset}{EvalSpec dataset on Hugging Face}. The release README explains how to download the dataset, recompute the statistics, audit the results, and verify the case-study scores.

\section{LLM Extraction Configuration}
\label{app:extraction-config}

Table~\ref{tab:extraction-config} lists the configuration used for all
arXiv-paper extraction. Each paper was processed in one chat-completion
request that carried the same extraction instruction (App.~\ref{app:extraction-prompt}) followed by the paper's full text, fetched
as arXiv HTML. The resulting records are audited in \S\ref{sec:extraction-validation}, with per-paper detail in
App.~\ref{app:audit}.

\begin{table}[t]
\centering
\small
\begin{tabular}{@{}p{2.4cm}p{4.8cm}@{}}
\toprule
\textbf{Parameter} & \textbf{Value} \\
\midrule
Extraction model & \texttt{anthropic/}\allowbreak\texttt{claude-haiku-4.5} \\
API & OpenRouter chat completions \\
Requests & one per paper (single call) \\
Temperature & 0.0 \\
Max output tokens & not set (provider default) \\
Request timeout & 120\,s \\
Input & arXiv HTML rendered to plain text \\
Input budget & 100{,}000 characters, with section-aware truncation for longer papers \\
Placeholders & \texttt{\{own\_model\}}: the paper's primary model name(s); \texttt{\{text\}}: the paper's plain text \\
Extraction dates & 44 papers on 2026-05-24; 54 on 2026-06-25; 2 in April 2026 \\
\bottomrule
\end{tabular}
\caption{Configuration of the LLM extraction pipeline. Extraction dates are
recorded per record (\texttt{retrieved\_timestamp}); the two April-2026 extractions are arXiv:2404.00934 and arXiv:2506.05176.}
\label{tab:extraction-config}
\end{table}

\subsection{Extraction Prompt}
\label{app:extraction-prompt}

The extraction instruction is reproduced below in full, as sent to the model. It is
split into six parts for readability; the model receives them concatenated as a single user message, in this order. The two runtime placeholders (Table~\ref{tab:extraction-config}) are kept symbolic. Long lines are wrapped for typesetting; no other changes were made.

\begin{promptbox}{Extraction prompt (part 1 of 6): role, task, and global configuration fields}
\begin{lstlisting}[style=prompttext]
You are an expert at reading ML papers. Extract evaluation results and configuration for ALL models evaluated in this paper.

The paper's primary model(s): {own_model}
Mark these (and their variants/sizes) as is_baseline=false.
Mark ALL other models as is_baseline=true.

Return a JSON object with:
1. "global_config" — shared evaluation settings across all models/benchmarks:
   - eval_harness: string or null. The named evaluation framework, ONLY if the paper explicitly names one. Use the EXACT VERBATIM name the paper gives the tool — INCLUDING when the paper renames its own fork or extension. Do NOT canonicalize a custom-named fork to its parent library. Examples: if the paper says "We release our Prompted Language Model Evaluation Harness", the value is "Prompted Language Model Evaluation Harness" (the fork's name), NOT "lm-evaluation-harness" (the parent). If the paper says "we use lm-evaluation-harness package (Gao et al., 2021)", the value is "lm-evaluation-harness" (the paper's actual wording). If the paper says "eval-harness [Gao et al., 2023]", use "eval-harness". Common tools: "lm-evaluation-harness", "Evalverse", "HAI-LLM", "Catwalk", "bigcode-evaluation-harness", "lighteval", "mteb". For internal/proprietary tools without a public name, use "internal". Use null if the paper says nothing about evaluation infrastructure.
   - eval_harness_applies_to_all: boolean. Set to true ONLY when the paper explicitly says the named harness was used for EVERY benchmark (e.g., "all evaluations were run with lm-eval-harness"). Set to false (the default) when the paper attributes the harness to only some benchmarks (e.g., "we used X for the commonsense reasoning suite") or when the paper names a harness in passing without specifying coverage. WHEN IN DOUBT, USE FALSE.
   - eval_library_version: string or null (version of the evaluation framework)
   - seed: integer or list (random seeds used)
\end{lstlisting}
\end{promptbox}

\begin{promptbox}{Extraction prompt (part 2 of 6): per-model and per-benchmark fields}
\begin{lstlisting}[style=prompttext]
2. "models" — an array of objects, one per model evaluated. Each model object has:
   - model_name: string (e.g., "Llama-3-8B", "GPT-4", "Qwen2-72B-Instruct")
   - model_family: string or null (e.g., "Llama 3", "GPT-4", "Qwen2")
   - developer: string or null (organization that created the model, e.g., "Meta", "OpenAI", "DeepSeek")
   - is_baseline: boolean (true=comparison model, false=paper's own model)
   - benchmarks: array of objects, one per benchmark. Each benchmark has:
     - benchmark_name: string (e.g., "MMLU", "GSM8K", "HumanEval")
     - score: number or null (the reported score/accuracy)
     - metric_name: string (e.g., "accuracy", "pass@1", "F1", "perplexity")
     - lower_is_better: boolean or null (true for perplexity/loss, false for accuracy/F1)
     - score_range: string or null (e.g., "0-100", "0-1", "1-inf")
     - n_shot: integer or null
     - temperature: float or null
     - prompt_template: string or null (e.g., "chain-of-thought", "direct")
     - decoding_strategy: string or null (e.g., "greedy", "nucleus sampling")
\end{lstlisting}
\end{promptbox}

\begin{promptbox}{Extraction prompt (part 3 of 6): per-benchmark harness attribution rules}
\begin{lstlisting}[style=prompttext]
     - eval_harness: string or null. Per-benchmark harness assignment. Set to the named harness ONLY if the paper EXPLICITLY attributes THIS specific benchmark to that harness (e.g., "we use lm-eval-harness for MMLU"). DO NOT set this just because the paper names a harness somewhere — many papers use the named harness for some benchmarks but use different pipelines for others. **Use the EXACT VERBATIM fork name from the paper** — if the paper says "Prompted Language Model Evaluation Harness", that is the value (not "lm-evaluation-harness"). The benchmark-level eval_harness MUST match the global_config.eval_harness string when the benchmark is in the group covered by the named tool. **Group attributions count**: if the paper attributes the named harness to a specific group of benchmarks (e.g., "our open-access models", "the commonsense reasoning suite", "for chain-of-thought results", "across all aforementioned tasks"), set this field for every benchmark that fits the described group — not only the benchmarks named in the same sentence as the harness. Leave as null when the benchmark is run via any of:
       * a generative-task pipeline (machine translation like FLORES, summarization like XLSum)
       * an LLM-as-judge evaluation (e.g., GPT-4 win-rates, dolly open-ended)
       * a human-rater evaluation
       * a code-execution sandbox (HumanEval, MBPP) when the paper does not name the harness
       * a proof-assistant evaluation (Isabelle, Lean, Coq)
       * a majority-voting / self-consistency aggregation beyond the harness's default
       * a separate pipeline the paper describes (custom probes, MTEB embedding eval, HELM, etc.) that is distinct from the named harness
       * any benchmark for which the paper does not explicitly say (directly or via a group attribution) which tool produced the score

Include ALL models mentioned in results tables — both the paper's own models AND baselines/competitors.
Focus on EVALUATION SETUP, not training. Only extract what is EXPLICITLY stated.
Use null for fields where no information is found.
\end{lstlisting}
\end{promptbox}

\begin{promptbox}{Extraction prompt (part 4 of 6): few-shot examples}
\begin{lstlisting}[style=promptjson]
Example 1 — paper names a harness for ALL benchmarks (Sheared-LLaMA-style):

```json
{
  "global_config": {
    "eval_harness": "lm-evaluation-harness",
    "eval_harness_applies_to_all": true,
    "eval_library_version": null,
    "seed": null
  },
  "models": [
    {
      "model_name": "ExampleModel-7B",
      "model_family": "ExampleModel",
      "developer": "ExampleOrg",
      "is_baseline": false,
      "benchmarks": [
        {
          "benchmark_name": "MMLU",
          "score": 68.4,
          "metric_name": "accuracy",
          "lower_is_better": false,
          "score_range": "0-100",
          "n_shot": 5,
          "temperature": null,
          "prompt_template": "direct",
          "decoding_strategy": "greedy",
          "eval_harness": "lm-evaluation-harness"
        },
        {
          "benchmark_name": "HellaSwag",
          "score": 75.2,
          "metric_name": "accuracy",
          "lower_is_better": false,
          "score_range": "0-100",
          "n_shot": 0,
          "temperature": null,
          "prompt_template": "direct",
          "decoding_strategy": "greedy",
          "eval_harness": "lm-evaluation-harness"
        }
      ]
    }
  ]
}
```

\end{lstlisting}
\end{promptbox}

\begin{promptbox}{Extraction prompt (part 5 of 6): few-shot examples, continued}
\begin{lstlisting}[style=prompttext]

Example 2 — paper names a harness for SOME benchmarks but not others (Aya-23-style, Nemotron-4-style):

```json
{
  "global_config": {
    "eval_harness": "lm-evaluation-harness",
    "eval_harness_applies_to_all": false,
    "eval_library_version": null,
    "seed": null
  },
  "models": [
    {
      "model_name": "ExampleModel-7B",
      "model_family": "ExampleModel",
      "developer": "ExampleOrg",
      "is_baseline": false,
      "benchmarks": [
        {
          "benchmark_name": "MMLU",
          "score": 68.4,
          "metric_name": "accuracy",
          "n_shot": 5,
          "prompt_template": "direct",
          "decoding_strategy": "greedy",
          "eval_harness": "lm-evaluation-harness"
        },
        {
          "benchmark_name": "FLORES-200",
          "score": 32.1,
          "metric_name": "BLEU",
          "n_shot": 0,
          "eval_harness": null
        },
        {
          "benchmark_name": "Dolly Open-Ended (GPT-4 judge)",
          "score": 55.0,
          "metric_name": "win-rate",
          "eval_harness": null
        }
      ]
    }
  ]
}
```
\end{lstlisting}
\end{promptbox}

\begin{promptbox}{Extraction prompt (part 6 of 6): few-shot examples (continued), closing instruction, and paper text}
\begin{lstlisting}[style=prompttext]

Example 3 — paper builds and releases its own renamed fork of a standard harness (BLOOM-style); fork name must be used verbatim:

```json
{
  "global_config": {
    "eval_harness": "Prompted Language Model Evaluation Harness",
    "eval_harness_applies_to_all": false,
    "eval_library_version": null,
    "seed": null
  },
  "models": [
    {
      "model_name": "ExampleModel-176B",
      "model_family": "ExampleModel",
      "developer": "ExampleOrg",
      "is_baseline": false,
      "benchmarks": [
        {
          "benchmark_name": "WMT14-en-fr",
          "score": 28.4,
          "metric_name": "BLEU",
          "n_shot": 0,
          "eval_harness": "Prompted Language Model Evaluation Harness"
        },
        {
          "benchmark_name": "HumanEval",
          "score": 15.5,
          "metric_name": "pass@1",
          "n_shot": 0,
          "eval_harness": null
        }
      ]
    }
  ]
}
```

Return ONLY valid JSON, no other text.

Paper text:
{text}
\end{lstlisting}
\end{promptbox}

\section{Score-Verification Audit Detail}
\label{app:audit}

Table~\ref{tab:score-ann-app} reports per-paper entry counts, precision, and recall for the score-extraction audit (\S\ref{sec:extraction-validation}).

\begin{table}[ht]
\centering
\setlength{\tabcolsep}{4pt}
\resizebox{\columnwidth}{!}{%
\begin{tabular}{lrrrr}
\toprule
Paper & arXiv ID & Entries & Prec. & Rec. \\
\midrule
Kimi-Audio \citep{kimiteam2025kimiaudio} & 2504.18425 & 249 & 86.7\% & 100\% \\
Mistral 7B \citep{jiang2023mistral7b} & 2310.06825 &  62 & 100\%  & 96.9\% \\
Llama-Embed-Nemotron-8B \citep{babakhin2025llamaembednemotron8buniversaltextembedding}  & 2511.07025 & 280 & 100\%  & 98.2\% \\
Sailor \citep{dou2024sailor} & 2404.03608 & 205 & 100\%  & 83.3\% \\
Phi-4-reasoning-vision \citep{phi4reasoningvision2026} & 2603.03975 & 150 & 100\%  & 100\% \\
Instella \citep{instella2025} & 2511.10628 & 322 & 99.7\% & 79.7\% \\
SOLAR 10.7B \citep{kim2023solar} & 2312.15166 & 168 & 100\%  & 85.7\% \\
TinyLlama \citep{zhang2024tinyllama} & 2401.02385 & 105 & 92.4\% & 100\% \\
Phi-3 \citep{abdin2024phi3} & 2404.14219 & 276 & 100\%  & 51.9\% \\
Gemma 2 \citep{gemma2report} & 2408.00118 & 210 & 96.2\% & 81.4\% \\
\midrule
Total                    &            & 2{,}027 & 97.5\% & 81.4\% \\
\bottomrule
\end{tabular}%
}
\caption{Per-paper entries, precision, and recall in the score-extraction audit. Precision is the share of extracted triples that match the paper; recall is the share of the paper's table entries that were recovered correctly.}
\label{tab:score-ann-app}
\end{table}

\section{Harness and Metadata Audit Methodology}
\label{app:harness}

For each of the ten audit papers, we retrieved the arXiv HTML and manually verified the extractor's per-row
\texttt{eval\_library.name} value against the complete source paper, including its appendices. The audit operates at the (model, benchmark) row level rather than
the paper level, because a single paper can use a named harness for some
benchmarks and a separate pipeline (machine-translation suite, code
sandbox, LLM-as-judge, proof assistant) for others.

\paragraph{Strict-match rubric} A row is \textsc{true} only if the
extractor's harness label names the tool that the paper attributes to
that (model, benchmark) cell. Name variants of the same library are
interchangeable: ``eval-harness'', ``lm-evaluation-harness'',
``Language Model Evaluation Harness'', and ``LM-Evaluation Harness'' all
refer to EleutherAI's library. A separately released fork (e.g., BLOOM's
Prompted Language Model Evaluation Harness, a promptsource-extended fork)
requires a verbatim match: the extractor must return the fork's name, not
the parent library's, because the two tools can produce different scores
on the same input.

\paragraph{Sample composition} The \textsc{with-harness} pool has five
papers (BLOOM, Llemma, Sheared LLaMA, Aya 23, Nemotron-4 15B) covering
817 audit rows; the \textsc{without-harness} pool has five (Code Llama, Mamba,
Reka, Jamba, a Llama-2-related survey paper) covering 869 abstention rows. The two
pools are disjoint from the score-verification sample
(App.~\ref{app:audit}).

\paragraph{Metadata-field audit} The third audit (\S\ref{sec:extraction-validation}) covered every populated value of \texttt{n\_shot}, \texttt{temperature}, \texttt{prompt\_template}, and \texttt{decoding\_strategy} in the records of six papers disjoint from both pools above (Table~\ref{tab:metadata-audit-app}). Gemini 3.5 Flash \citep{geminiflash2026} read each paper at temperature 0 and judged every value as \emph{matching} (the paper states the value), \emph{contradicting} (the paper states a different value), or \emph{unstated} (the paper is silent, so the value is a pipeline default or guess), using the prompt below.

\begin{table}[H]
\centering
\small
\setlength{\tabcolsep}{2pt}%
\resizebox{\columnwidth}{!}{%
\begin{tabular}{lrrrrr}
\toprule
Paper & arXiv ID & Values & Stated & Agr. & Def. \\
\midrule
\makecell[l]{StarCoder 2\\ \citep{lozhkov2024starcoder2}} & 2402.19173 & 1{,}595 & 800   & 98.8\%  & 49.8\% \\
\makecell[l]{DeepSeek-Coder-V2\\ \citep{deepseekai2024deepseekcoderv2}} & 2406.11931 & 1{,}113 & 401   & 100\%   & 64.0\% \\
\makecell[l]{Granite Code\\ \citep{mishra2024granite}} & 2405.04324 & 1{,}070 & 752   & 91.0\%  & 29.7\% \\
\makecell[l]{Gemma 3\\ \citep{gemmateam2025gemma3}} & 2503.19786 & 989   & 829   & 95.7\%  & 16.2\% \\
\makecell[l]{Qwen3\\ \citep{qwenteam2025qwen3}} & 2505.09388 & 750   & 550   & 100\%   & 26.7\% \\
\makecell[l]{OpenELM\\ \citep{mehta2024openelm}} & 2404.14619 & 576   & 184   & 100\%   & 68.1\% \\
\midrule
\textbf{Total}    &  & \textbf{6{,}093} & \textbf{3{,}516} & \textbf{96.8\%} & \textbf{42.3\%} \\
\bottomrule
\end{tabular}%
}

\caption{Metadata-field audit by paper. Values is the count of populated
\texttt{n\_shot}, \texttt{temperature}, \texttt{prompt\_template}, and
\texttt{decoding\_strategy} entries; Stated counts values the paper explicitly
states; Agr.\ (agreement) is the share of stated values matching the extraction;
Def.\ (defaults) is the share of values the paper never states.}
\label{tab:metadata-audit-app}
\end{table}

\begin{promptbox}{Metadata-audit judge prompt}
\begin{lstlisting}[style=prompttext]
You are auditing metadata extracted from an ML paper. For each row below,
a pipeline extracted a value for a field describing how a benchmark was evaluated:
- n_shot: number of in-context examples
- temperature: sampling temperature
- prompt_template: e.g. "direct", "chain-of-thought"
- decoding_strategy: e.g. "greedy", "nucleus sampling"

Read the paper text and judge each row:
- "matching": the paper explicitly states this value (for this benchmark, or as a
  clearly applicable global statement) and it agrees with the extracted value.
- "contradicting": the paper explicitly states a different value.
- "unstated": the paper does not state any value for this field/benchmark, so the
  extracted value cannot come from the paper (it is a guess or a default).

Judge ONLY from the paper text. Return ONLY a JSON array, one object per row:
{"row_id": <int>, "verdict": "matching"|"contradicting"|"unstated", "found": <value stated in the paper, or null>}

Rows to judge:
{rows}

Paper text:
{text}
\end{lstlisting}
\end{promptbox}

\FloatBarrier
\section{Metadata Coverage Table}
\label{app:coverage}

Table~\ref{tab:coverage-app} reports the numerical values underlying the
coverage bar chart in Figure~\ref{fig:coverage} (\S\ref{sec:coverage-results}).

\begin{table}[ht]
\centering
\small
\begin{tabular}{lccc}
\toprule
 & Full & 10-source & 9-source \\
Field & dataset & subset & (excl.\ OLv2) \\
\midrule
n\_shot & 80.5\% & 98.0\% & 71.0\% \\
harness$^{\dagger}$ & 63.2\% & 93.2\% & 0.0\% \\
chain\_of\_thought & 50.0\% & 77.6\% & 0.0\% \\
prompt\_template & 14.1\% & 0.0\% & 0.0\% \\
temperature & 3.1\% & 0.0\% & 0.0\% \\
\bottomrule
\end{tabular}
\caption{Metadata coverage: share of records with a non-null, non-\texttt{unknown} value under any provenance tag (\S\ref{sec:corpus-construction}). Full dataset: 46{,}559 records from 12 sources. 10-source subset: 28{,}755 leaderboard records, excluding the arXiv extraction and Papers With Code sources. The 9-source column removes OLv2, leaving 1{,}965
leaderboard records. $^{\dagger}$The harness row includes documentation-inferred values
(\texttt{lm\_eval} assigned to every OLv2 record from platform documentation, not returned by the source API); no leaderboard API returns a harness field.}
\label{tab:coverage-app}
\end{table}

Table~\ref{tab:coverage-persource} breaks coverage down by source. Only OLv2
has harness or CoT coverage, both documentation-inferred; across the other nine
sources, harness, prompt template, temperature, and CoT are uniformly 0.0\%.
Only the shot count survives, where the leaderboard's protocol fixes it.

\begin{table}[ht]
\centering
\small
\setlength{\tabcolsep}{4pt}
\begin{tabular}{lrrrrrr}
\toprule
Source & $N$ & shot & harn$^{\dagger}$ & prom. & temp & CoT \\
\midrule
OLv2          & 26{,}790 & 100 & 100 & 0 & 0 & 83.3 \\
\midrule
AlpacaEval 2  & 446 & 100 & 0 & 0 & 0 & 0 \\
BFCL          & 327 & 100 & 0 & 0 & 0 & 0 \\
BigCodeBench  & 280 & 100 & 0 & 0 & 0 & 0 \\
Chatbot Arena & 218 & 0   & 0 & 0 & 0 & 0 \\
EvalPlus      & 214 & 100 & 0 & 0 & 0 & 0 \\
HF Model Card & 207 & 5.8 & 0 & 0 & 0 & 0 \\
WildBench     & 122 & 0   & 0 & 0 & 0 & 0 \\
SWE-bench     & 117 & 100 & 0 & 0 & 0 & 0 \\
MT-Bench      & 34  & 0   & 0 & 0 & 0 & 0 \\
\bottomrule
\end{tabular}
\caption{Per-source metadata coverage (\%) for the ten leaderboard sources
(\S\ref{sec:coverage-results}); OLv2 (top) is separated from the other nine.
$^{\dagger}$Harness is documentation-inferred, not source-reported (cf.\ Table~\ref{tab:coverage-app}).}
\label{tab:coverage-persource}
\end{table}

\section{Raw OLv2 API Record}
\label{app:olv2-api}

A single record shows what a source API returns before harmonization
(\S\ref{sec:coverage-results}). The dataset behind the OLv2 leaderboard
(\texttt{open-llm-leaderboard/contents}, which also serves its API
\citep{openllmv2about}) carries 36 columns per model. Figure~\ref{fig:olv2-api} reproduces the
complete row for \texttt{google/gemma-2-9b} as the JSON object returned by
the dataset's public API (retrieved 2026-07-30; identical to the snapshot
from which our corpus was built). Emoji in field names are transliterated in
brackets, and the HTML display anchor in the \texttt{Model} field is
truncated; no other change was made.

\begin{figure}[ht]
\scriptsize
\begin{verbatim}
{
  "eval_name": "google_gemma-2-9b_bfloat16",
  "Precision": "bfloat16",
  "Type": "[green] pretrained",
  "T": "[green]",
  "Weight type": "Original",
  "Architecture": "Gemma2ForCausalLM",
  "Model": "<a target=\"_blank\"
    href=\"https://huggingface.co/google/gemma-2-9b\",
  "fullname": "google/gemma-2-9b",
  "Model sha": "beb0c08e9eeb0548f3aca2ac8707928",
  "Average [up]": 21.205286776100692,
  "Hub License": "gemma",
  "Hub [hearts]": 653,
  "#Params (B)": 9.0,
  "Available on the hub": true,
  "MoE": false,
  "Flagged": false,
  "Chat Template": false,
  "CO2 cost (kg)": 8.61623967949076,
  "IFEval Raw": 0.20398320899657355,
  "IFEval": 20.398320899657357,
  "BBH Raw": 0.5377373397621884,
  "BBH": 34.09681853589784,
  "MATH Lvl 5 Raw": 0.13444108761329304,
  "MATH Lvl 5": 13.444108761329304,
  "GPQA Raw": 0.3288590604026846,
  "GPQA": 10.514541387024611,
  "MUSR Raw": 0.4461145833333333,
  "MUSR": 14.297656250000001,
  "MMLU-PRO Raw": 0.4103224734042553,
  "MMLU-PRO": 34.48027482269504,
  "Merged": false,
  "Official Providers": true,
  "Upload To Hub Date": "2024-06-24",
  "Submission Date": "2024-07-11",
  "Generation": 0,
  "Base Model": "google/gemma-2-9b"
}
\end{verbatim}
\caption{The complete OLv2 API response for \texttt{google/gemma-2-9b}.}
\label{fig:olv2-api}
\end{figure}

Three observations follow. First, the payload identifies the evaluated
artifact precisely: the exact weight revision (\texttt{Model sha}), the
numeric precision, and whether a chat template was applied. Second, every
benchmark carries both a raw and a display value, and the two differ
materially (BBH 53.77 vs.\ 34.10, the pair discussed in \S\ref{sec:cases};
GPQA 32.89 vs.\ 10.51). Third, no column records the evaluation protocol:
the payload contains no harness, scoring-mode, prompt-template, or
temperature field, so this information is already absent from the source's
own machine-readable record. Of the 36 columns, circulating records
retain little more than the model name and the six display scores; the
revision hash, precision, raw values, and the \texttt{Flagged} marker are
dropped, so normalization provenance and weight identity cannot be recovered
downstream.

\section{OLv2 Direction Across Paired Benchmarks}
\label{app:olv2-direction}

Section~\ref{sec:prevalence} reports that OLv2 scores are lower than those of other sources in
37 of 42 BBH comparisons and 19 of 24 MMLU-Pro comparisons. A comparison is one model for which
OLv2 and at least one other source report the same normalized benchmark name,
under the normalization used for the collision counts. Where several other sources report the model, the OLv2 score is compared with their median. In 62 of the 66 comparisons, the other sources are arXiv-extracted papers; in four (two per benchmark), the only other source is a Hugging Face model card. The 66 comparisons are
23\% of the 291 collisions.

\FloatBarrier
\section{Case-Study Score Tables}
\label{app:casetables}

\begin{table}[ht]
\centering
\small
\setlength{\tabcolsep}{4pt}%
\resizebox{\columnwidth}{!}{%
\begin{tabular}{lll}
\toprule
Source & Score & Notes \\
\midrule
OLv2 (lm-eval, log-likelihood) & 21.12 & 3-shot \\
Jamba paper & 55.10 & CoT generation \\
RecurrentGemma paper & 55.10 & CoT generation \\
MAmmoTH2 paper & 57.40 & CoT generation \\
(BigBench-Hard alias) & 59.60 & CoT generation \\
\bottomrule
\end{tabular}%
}
\caption{Gemma-7B BBH scores across sources (\S\ref{sec:bbh}). The
34--38\,pp gap combines two undocumented choices: OLv2 ranks fixed answer choices by
log-likelihood (raw \texttt{acc\_norm} 43.62) where the model papers use
CoT generation, and OLv2 then normalizes that raw score to 21.12 for display. The final row is reported under the surface label ``BigBench-Hard'' and enters the collision counts under
the normalized name BBH.}
\label{tab:bbh-app}
\end{table}

\begin{table}[!ht]
\centering
\small
\setlength{\tabcolsep}{2pt}%
\resizebox{\columnwidth}{!}{%
\begin{tabular}{llll}
\toprule
Source & arXiv ID & Score & Notes \\
\midrule
\makecell[l]{OLv2 (lm-eval, log-lik.)\\ \citep{openllmv2about}} & -- & 34.10 & 3-shot \\
\makecell[l]{SEA-LION paper\\ \citep{ng2025sealion}} & 2504.05747 & 34.10 & shared pipeline origin \\
\makecell[l]{Gemma 2 report\\ \citep{gemma2report}} & 2408.00118 & 68.20 & CoT generation (3-shot) \\
\makecell[l]{Gemma 3 report\\ \citep{gemmateam2025gemma3}} & 2503.19786 & 69.00 & CoT generation (0-shot) \\
\makecell[l]{Gemma 3 report\\ \citep{gemmateam2025gemma3}} & 2503.19786 & 69.40 & CoT generation \\
\bottomrule
\end{tabular}%
}
\caption{Five Gemma-2-9B BBH scores from four sources (\S\ref{sec:sealion}).
The scores form two clusters: the OLv2 value and the identical SEA-LION value
(log-likelihood ranking), and the Gemma reports (CoT generation).}
\label{tab:sealion-app}
\end{table}

\FloatBarrier
\section{EEE Records for the Case Studies}
\label{app:eee-caserecords}

In the released data, the case-study collisions (\S\ref{sec:cases}) and the GSM8K prompt-format contrast (\S\ref{sec:gsm8k}) are each a \emph{pair} of EEE records:
one benchmark label (\texttt{evaluation\_name}), the same model
(\texttt{model\_info.name}), and two \texttt{score\_details.score} values. Each pair differs in one or two configuration choices, and in every case
at least one of them is recorded only implicitly
(\texttt{metric\_name}, \texttt{chain\_of\_thought}) or not at all. Table~\ref{tab:eee-record-example} shows one full record to illustrate the
field layout; Tables~\ref{tab:eee-case-bbh}--\ref{tab:eee-case-belebele} then
show each pair field by field (shared fields span both columns). The \texttt{source\_name} row gives each record's provenance (the
reporting paper, the OLv2 leaderboard, or our controlled run) rather than the raw pipeline tag.

\begin{table}[p]
\centering
\small
\resizebox{\ifdim\width>\columnwidth\columnwidth\else\width\fi}{!}{%
\begin{tabular}{@{}ll@{}}
\toprule
\textbf{Schema path} & \textbf{Value} \\
\midrule
\multicolumn{2}{@{}l}{\texttt{model\_info}} \\
\quad \texttt{name} & Qwen2.5-14B-Instruct \\
\multicolumn{2}{@{}l}{\texttt{eval\_library}} \\
\quad \texttt{name} & lm-evaluation-harness \\
\multicolumn{2}{@{}l}{\texttt{source\_metadata}} \\
\quad \texttt{source\_name} & controlled run (this work) \\
\multicolumn{2}{@{}l}{\texttt{evaluation\_results[0]}} \\
\quad \texttt{evaluation\_name} & GSM8K \\
\quad \texttt{metric\_config.metric\_name} & \texttt{exact\_match} \\
\quad \texttt{score\_details.score} & $58.5$ \\
\quad \texttt{generation\_args.shots} & $5$ \\
\quad \texttt{generation\_args.temperature} & $0$ \\
\quad \texttt{generation\_args.prompt\_template} & \texttt{plain} \\
\bottomrule
\end{tabular}%
}
\caption{One filled EEE record, the \texttt{plain}-prompt GSM8K,
Qwen2.5-14B-Instruct entry (cf.\ Table~\ref{tab:eee-case-gsm8k}), showing the four
top-level objects and the nested \texttt{generation\_args} methodology fields.}
\label{tab:eee-record-example}
\vspace{1.6em}

\resizebox{\ifdim\width>\columnwidth\columnwidth\else\width\fi}{!}{%
\begin{tabular}{@{}lll@{}}
\toprule
\textbf{Schema field} & \textbf{OLv2} & \textbf{RecurrentGemma} \\
\midrule
\texttt{model\_info.name} & \multicolumn{2}{l}{Gemma-7B} \\
\texttt{source\_name} & OLv2 & RecurrentGemma \\
\texttt{evaluation\_name} & \multicolumn{2}{l}{BBH} \\
\texttt{metric\_name} & \texttt{acc\_norm} & \texttt{accuracy} \\
\texttt{score} & $21.12$ & $55.10$ \\
\texttt{shots} & $3$ & -- \\
\texttt{chain\_of\_thought} & false & -- \\
\bottomrule
\end{tabular}%
}
\caption{BBH, Gemma-7B: $21.12$ (OLv2, log-likelihood ranking,
leaderboard-normalized from raw \texttt{acc\_norm} $43.62$) vs.\ $55.10$
(RecurrentGemma paper, CoT generation). The scoring
mode is the
deciding field; it is visible only implicitly, and only on the leaderboard side,
through \texttt{metric\_name} (\texttt{acc\_norm}) and
\texttt{chain\_of\_thought}. The paper states no protocol for this row (--).}
\label{tab:eee-case-bbh}
\vspace{1.6em}

\begin{tabular}{@{}l@{\hspace{2.4em}}l@{\hspace{3.2em}}l@{}}
\toprule
\textbf{Schema field} & \textbf{\texttt{plain}} & \textbf{\texttt{cot}} \\
\midrule
\texttt{model\_info.name} & \multicolumn{2}{l}{Qwen2.5-14B-Instruct} \\
\texttt{eval\_library.name} & \multicolumn{2}{l}{lm-evaluation-harness} \\
\texttt{source\_name} & \multicolumn{2}{l}{controlled run (this work)} \\
\texttt{evaluation\_name} & \multicolumn{2}{l}{GSM8K} \\
\texttt{metric\_name} & \multicolumn{2}{l}{\texttt{exact\_match}} \\
\texttt{score} & $58.5$ & $2.5$ \\
\texttt{shots} & \multicolumn{2}{l}{$5$} \\
\texttt{temperature} & \multicolumn{2}{l}{$0$} \\
\texttt{prompt\_template} & \texttt{plain} & \texttt{cot} \\
\bottomrule
\end{tabular}
\caption{GSM8K, Qwen2.5-14B-Instruct: $58.5$ vs.\ $2.5$. Both records are
lm-evaluation-harness, five-shot, \texttt{temperature}~$0$,
\texttt{metric\_name} \texttt{exact\_match}; they differ only in
\texttt{prompt\_template} (\texttt{plain} vs.\ \texttt{cot}). The CoT
output omits the ``\texttt{\#\#\#\#}'' delimiter that the strict-match answer
parser expects (\S\ref{sec:gsm8k}).}
\label{tab:eee-case-gsm8k}
\end{table}

\begin{table}[p]
\centering
\small

\begin{tabular}{@{}lll@{}}
\toprule
\textbf{Schema field} & \textbf{Gemma rpt.} & \textbf{Phi-3 rpt.} \\
\midrule
\texttt{model\_info.name} & \multicolumn{2}{l}{Gemma-7B} \\
\texttt{source\_name} & Gemma report & Phi-3 report \\
\texttt{evaluation\_name} & \multicolumn{2}{l}{HellaSwag} \\
\texttt{metric\_name} & \multicolumn{2}{l}{\texttt{accuracy}} \\
\texttt{score} & $81.20$ & $49.80$ \\
\texttt{shots} & $0$ & $5$ \\
\bottomrule
\end{tabular}
\caption{HellaSwag, Gemma-7B: $81.20$ (Gemma report, zero-shot) vs.\ $49.80$ (Phi-3
report, five-shot). Shot count alone is unlikely to explain the gap, and neither
report nor record states the scoring mode: both records carry the same
\texttt{metric\_name} and differ only in \texttt{shots}.}
\label{tab:eee-case-hellaswag}
\vspace{1.6em}

\begin{tabular}{@{}lll@{}}
\toprule
\textbf{Schema field} & \textbf{Code Llama} & \textbf{OLMo} \\
\midrule
\texttt{model\_info.name} & \multicolumn{2}{l}{Llama-2-Chat-7B} \\
\texttt{source\_name} & Code Llama & OLMo \\
\texttt{evaluation\_name} & \multicolumn{2}{l}{TruthfulQA} \\
\texttt{score} & $57.04$ & $26.30$ \\
\texttt{shots} & \multicolumn{2}{l}{$6$} \\
\bottomrule
\end{tabular}
\caption{TruthfulQA, Llama-2-Chat-7B: $57.04$ (six-shot, GPT-3 judge)
vs.\ $26.30$ (six-shot, fine-tuned Llama-2-7B judge). The records carry the same \texttt{shots} value, and neither populates the judge-model field. \textsc{EvalSpec} makes it mandatory through \texttt{judge\_model}
(\texttt{metric\_config.llm\_scoring.judges} in EEE; \S\ref{sec:evalspec}).}
\label{tab:eee-case-truthfulqa}
\vspace{1.6em}

\begin{tabular}{@{}lll@{}}
\toprule
\textbf{Schema field} & \textbf{Reka rpt.} & \textbf{Falcon2 rpt.} \\
\midrule
\texttt{model\_info.name} & \multicolumn{2}{l}{Mistral-7B} \\
\texttt{source\_name} & Reka report & Falcon2 report \\
\texttt{evaluation\_name} & \multicolumn{2}{l}{Belebele} \\
\texttt{score} & $32.80$ & $79.42$ \\
\texttt{shots} & $0$ & $5$ \\
\bottomrule
\end{tabular}
\caption{Belebele, Mistral-7B: $32.80$ (Reka report, zero-shot,
average over 150 languages) vs.\ $79.42$ (Falcon2 report, five-shot, English only). The records carry \texttt{shots} ($0$ vs.\ $5$), which explains much of the gap (\S\ref{sec:onenametwo}); the second difference, language scope,
is not recorded, which motivates
\textsc{EvalSpec}'s \texttt{benchmark\_variant} field (\S\ref{sec:evalspec}).}
\label{tab:eee-case-belebele}
\end{table}

\FloatBarrier
\section{Additional Case-Study Evidence}
\label{app:case-evidence}

\begin{figure}[t]\centering
\scalebox{1.0}{%
\begin{tikzpicture}
\colHellaSwag{0}
\end{tikzpicture}%
}
\caption{The HellaSwag specification conflict (\S\ref{sec:onenametwo}),
comparing two protocol variants as in Figure~\ref{fig:casestudies-unified}
($\Delta =$ bottom $-$ top, pp): Gemma-7B at 49.80 (Phi-3 report,
five-shot) vs.\ 81.20 (Gemma report, zero-shot). Neither paper reports
its scoring mode, so the panels reconstruct the plausible regimes and
the mechanism cannot be established.}
\label{fig:hellaswag-case}
\end{figure}
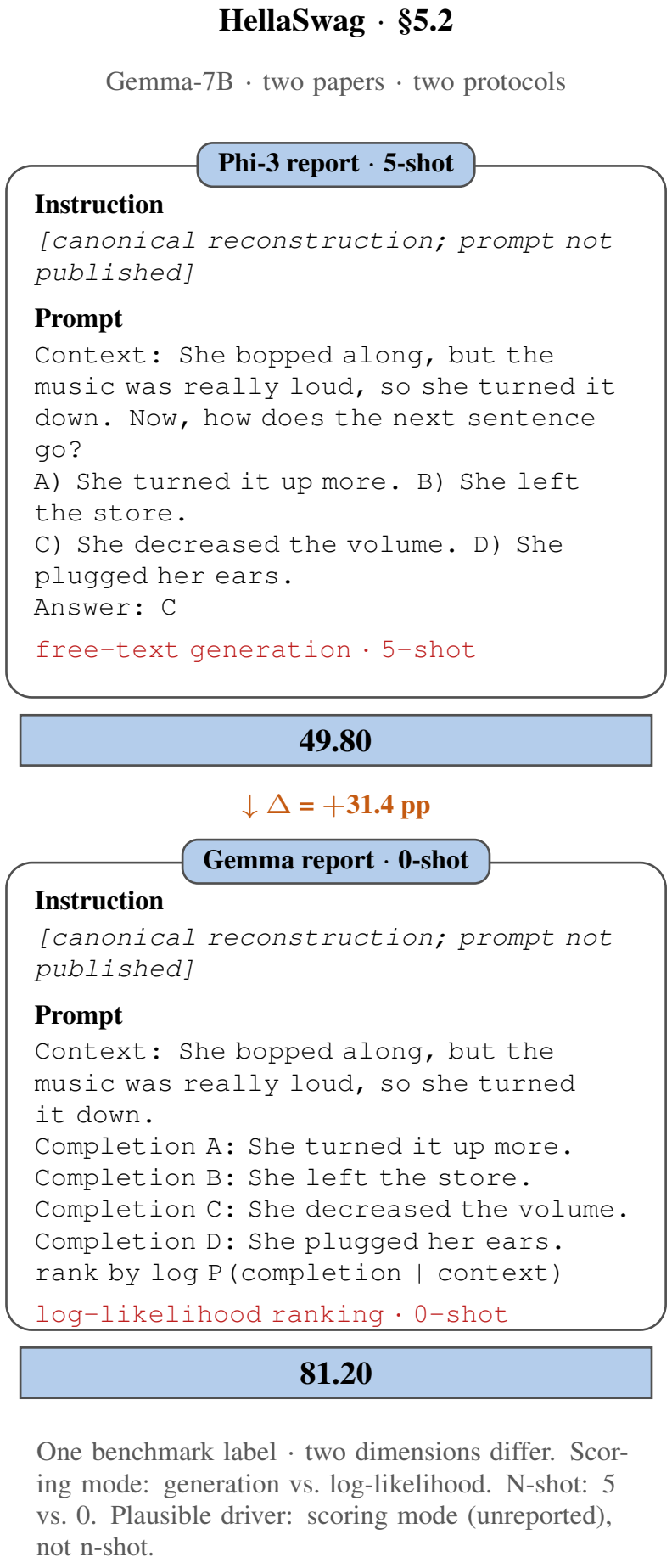

Figure~\ref{fig:hellaswag-case} reconstructs the two evaluation regimes
behind the HellaSwag collision (\S\ref{sec:hellaswag}), in the layout of
Figure~\ref{fig:casestudies-unified}: the same benchmark label covers a
five-shot evaluation in the Phi-3 report and a zero-shot evaluation in
the Gemma report, with the scoring mode unreported on both sides.

\subsection{MATH Level 5: The Math-Verify Answer-Parser Swap}
\label{app:math}
This is the second example in \S\ref{sec:protocol}: a parser-version change, as opposed to a scoring-mode difference. OLv2 scored MATH Level 5
(1{,}324 problems, four-shot) with a SymPy parser; in February 2025, Hugging Face
replaced it with Math-Verify and re-evaluated all models
\citep{kydlicek2025mathverify}. The old parser mishandled
\textbackslash{}boxed\{\} outputs, sets/matrices/intervals, and
numerical equivalence (e.g., $1/3$ vs.\ $0.333\ldots$); the swap raised scores
by $+4.66$\,pp on average over 3{,}751 models ($+8.27$ Algebra, $+6.93$
Prealgebra, up to ${\approx}90$\,pp individually). OLv2 records a submission
date but no evaluation timestamp, so pre- and post-transition scores cannot be
distinguished from the record: a model submitted in 2024 now carries a
post-transition score.

\subsection{TruthfulQA: Same Shot Count, Different Judge}

\label{app:truthfulqa}
An example from \S\ref{sec:onenametwo}. Llama-2-Chat-7B is recorded at 57.04 and 26.30, both labeled ``TruthfulQA'' \citep{lin2022truthfulqa}; both
use the generation-based metric (\% truthful and informative), not MC1/MC2. The
57.04 is from the Code Llama paper \citep{roziere2023codellama} (six-shot,
InstructGPT-format prompt, GPT-3 judge); the 26.30 is reported with the T\"ulu suite
\citep{ivison2023camels}, e.g., in the OLMo paper \citep{groeneveld2024olmo} (six-shot,
a fine-tuned Llama-2-7B judge). Both records carry the same shot count; the
documented difference behind the 31\,pp gap is the judge (GPT-3 vs.\ a fine-tuned Llama-2-7B), and neither record has a judge field. The judge-model experiment (App.~\ref{app:exp-judge}) shows that a judge change alone shifts scores and can change the model ranking.

\FloatBarrier
\section{\textsc{EvalSpec} Field Set}
\label{app:evalspec}

Table~\ref{tab:evalspec-fields} lists the complete \textsc{EvalSpec} field
set by compliance tier, motivated in \S\ref{sec:evalspec}.

\paragraph{Relation to the EEE schema}
The released records use EEE v0.2.1 \citep{evaleval2026everyevalever} extended with eight fields in three groups: evaluation protocol (\texttt{shots}, \texttt{chain\_of\_thought}, and \texttt{reasoning\_mode} in \texttt{generation\_args}), model identity (\texttt{parameter\_count}, \texttt{quantization}, and \texttt{model\_alignment} in \texttt{model\_info}), and dataset details (\texttt{dataset\_split} and \texttt{sample\_size} in each \texttt{source\_data} variant). The protocol group carries the fields whose coverage is audited in \S\ref{sec:coverage-results}.

\paragraph{The \texttt{scoring\_mode} controlled vocabulary}
\texttt{scoring\_mode} takes one of four values, defined by how the reported
score is produced. \textbf{log-likelihood}: the model assigns a probability to
each pre-specified answer option and the highest (length-normalized) token
log-probability is selected; no free text is generated. \textbf{generation}: the
model produces free text and the answer is extracted from it by a parser or
regex before scoring. \textbf{preference}: a judge (human or model) rates or
ranks outputs and the score is derived from those judgments (e.g., win rate,
Elo, or a 1--10 rubric rating). \textbf{execution}: the output is run against
test cases or a formal verifier and scored by the result (e.g., unit-test pass
rate, proof checking).

Multi-stage and hybrid pipelines are labeled by the stage that produces the
reported number, with the composite recorded in \texttt{benchmark\_variant}. A
pipeline that ranks candidates by log-likelihood and then generates a rationale
is \textbf{log-likelihood} if the ranked selection is scored and
\textbf{generation} if the generated text is scored. A preference judge applied to a short answer extracted from free text is \textbf{preference} when the rating is the score and \textbf{generation} when the extracted answer is matched against a key. CoT followed by a multiple-choice post-check is labeled by the final selection mechanism. When two stages contribute to a
single merged score, the primary stage is recorded in \texttt{scoring\_mode} and the secondary stage named in \texttt{benchmark\_variant}.

\begin{table}[ht]
\centering
\small
\setlength{\tabcolsep}{4pt}
\resizebox{\columnwidth}{!}{%
\begin{tabular}{llll}
\toprule
\textsc{EvalSpec}-R field & OLv2 & SEA-LION & Gemma rpt. \\
\midrule
\texttt{model\_id}      & gemma-2-9b & gemma-2-9b & gemma-2-9b \\
\texttt{benchmark\_id}  & BBH        & BBH        & BBH \\
score                   & 34.10      & 34.10      & 68.2--69.4 \\
\texttt{scoring\_mode}  & log-lik.   & log-lik.   & generation \\
\texttt{harness\_name}  & lm\_eval  & lm\_eval  & (CoT pipe) \\
\texttt{n\_shot}        & 3          & 3          & 0--3 \\
\texttt{evaluation\_timestamp}& --        & --        & -- \\
\bottomrule
\end{tabular}%
}
\caption{\textsc{EvalSpec}-R instantiated for the Gemma-2-9B BBH collision (\S\ref{sec:sealion}). Columns show the
\emph{underlying} configuration each score was produced under, reconstructed from
documentation and the source papers; the source records carry neither a
scoring mode nor an evaluation timestamp.
\texttt{scoring\_mode} separates the 34.10 pair from the Gemma reports, and
a recorded \texttt{harness\_name} with a distinct \texttt{evaluation\_timestamp} would
distinguish a re-import by SEA-LION from an independent re-run.}
\label{tab:evalspec-worked}
\end{table}

\paragraph{A conformant record} Figure~\ref{fig:evalspec-json} shows an
\textsc{EvalSpec}-R record for the OLv2 Gemma-2-9B BBH score (\S\ref{sec:sealion}).
The OLv2 API returns none of the fields below \texttt{score}
(App.~\ref{app:olv2-api}), although each is known at evaluation time.

\begin{figure}[ht]
\small
\begin{verbatim}
{
  "model_id": "google/gemma-2-9b",
  "benchmark_id": "bbh",
  "score": 34.10,
  "scoring_mode": "log-likelihood",
  "harness_name": "lm-evaluation-harness",
  "harness_version": "<version>",
  "n_shot": 3,
  "benchmark_variant": "bbh",
  "judge_model": null,
  "evaluation_timestamp": "<ISO-8601>",
  "prompt_template_hash": "sha256:<hash>"
}
\end{verbatim}
\caption{An \textsc{EvalSpec}-R conformant record for the OLv2 Gemma-2-9B
BBH score (\S\ref{sec:sealion}); placeholders ($\langle\cdot\rangle$) mark
values the producer fills at evaluation time.}
\label{fig:evalspec-json}
\end{figure}

The released emission hook fills the placeholders of Figure~\ref{fig:evalspec-json} automatically.
Figure~\ref{fig:hook-output} shows the record it writes for the Qwen2.5-14B GSM8K cell of the factorial grid (App.~\ref{app:exp-grid}; \texttt{plain} format, five-shot, temperature 0, seed 42): seven
of the thirteen Required fields and two Recommended fields are populated with no extra instrumentation, including \texttt{scoring\_mode} (read from the task's
\texttt{output\_type}), and each value is tagged \texttt{source-reported}. The figure shortens the template hash and omits the \texttt{task\_version} and \texttt{metric} keys that the hook also writes. The recorded hash covers the task's prompt template only; a conformant \texttt{prompt\_template\_hash} additionally covers the system instruction and chat template.

\begin{figure}[ht]
\small
\begin{verbatim}
{
  "model_id": "Qwen/Qwen2.5-14B-Instruct",
  "benchmark": "gsm8k",
  "score": 0.585,
  "scoring_mode": "generation",
  "harness_name": "lm-evaluation-harness",
  "harness_version": "0.4.11",
  "n_shot": 5,
  "random_seed": 42,
  "evaluation_timestamp": "2026-04-19T11:41:04Z",
  "prompt_template_hash": "sha256:4c78...",
  "temperature": 0.0,
  "evidence_source": "source-reported"
}
\end{verbatim}
\caption{\textsc{EvalSpec} record written by the released hook for an lm-evaluation-harness GSM8K run of the factorial grid (abridged; cf.\ the placeholders in Figure~\ref{fig:evalspec-json}). The three judge fields do not apply because GSM8K uses no judge.}
\label{fig:hook-output}
\end{figure}

\section{Practitioner Reference: Benchmark Scoring Modes and Variants}
\label{app:scoring-ref}
Table~\ref{tab:scoring-ref} maps widely used benchmarks to the scoring mode they
are \emph{typically} run under and to the reporting variants that most often shift
their scores, so a reader can anticipate where a mode or variant mismatch
(\S\ref{sec:cases}) matters. The mapping is a practical default, not a
definition: a benchmark can be run under another mode (e.g., MMLU by generation),
which is why \texttt{scoring\_mode} is required rather than inferred.

\begin{table}[t]
\centering\small
\begin{tabular}{@{}p{0.24\columnwidth}p{0.30\columnwidth}p{0.34\columnwidth}@{}}
\toprule
\textbf{Benchmark} & \textbf{Typical scoring mode} & \textbf{Variants that move scores} \\
\midrule
MMLU & log-likelihood MC & \texttt{acc} vs.\ \texttt{acc\_norm}; letter vs.\ full-option; n-shot \\
ARC, OpenBookQA, WinoGrande & log-likelihood MC & \texttt{acc} vs.\ length-normalized \texttt{acc\_norm}; n-shot \\
HellaSwag & log-likelihood continuation & raw vs.\ length-normalized; n-shot (\S\ref{sec:hellaswag}) \\
GSM8K & generation + numeric parser & answer-extraction regex; CoT vs.\ plain; flexible vs.\ strict match \\
BBH & generation + CoT & CoT vs.\ direct; answer-extraction rule \\
TruthfulQA & log-likelihood (MC1/MC2) \emph{or} LLM-judge & MC vs.\ judge; judge model (App.~\ref{app:truthfulqa}) \\
HumanEval, MBPP & execution (pass@$k$) & $k$; test harness; prompt wrapping \\
AlpacaEval, MT-Bench, Arena & LLM-judge / preference & judge model; rubric; length control \\
\bottomrule
\end{tabular}
\caption{Common benchmarks, their typical scoring mode, and the reporting variants
that most often shift scores under a shared name.}
\label{tab:scoring-ref}
\end{table}

\section{Field-Coverage Crosswalk to HELM, LightEval, and OpenCompass}
\label{app:crosswalk}
Table~\ref{tab:crosswalk} maps the ten unconditional \textsc{EvalSpec} Required fields to how three widely used
platforms expose them: \checkmark\ a first-class, queryable field; $\sim$ present but
only implicitly or as an ad~hoc run parameter (recoverable, not labeled); and
$\times$ absent. The platforms log \emph{execution} context
(harness, shots, model hash) well but leave the \emph{scoring} contract
(generation-vs-log-likelihood mode, judge, parser) implicit, which is the gap the Required tier addresses. Because \textsc{EvalSpec} fields map onto EEE paths, the table also serves as an adapter target: a platform populates a conformant record by mapping its native configuration keys onto these fields.

\begin{table}[t]
\centering\footnotesize
\setlength{\tabcolsep}{3pt}
\begin{tabular}{@{}>{\raggedright\arraybackslash}p{0.46\columnwidth}ccc@{}}
\toprule
\textbf{\textsc{EvalSpec}-R field} & \textbf{HELM} & \textbf{\makecell{Light-\\Eval}} & \textbf{\makecell{Open-\\Compass}} \\
\midrule
\texttt{harness\_name/}\allowbreak\texttt{\_version} & \checkmark & \checkmark & $\sim$ \\
\texttt{n\_shot}                 & \checkmark & \checkmark & $\sim$ \\
\texttt{prompt\_template}\allowbreak\texttt{\_hash}  & $\sim$     & \checkmark & $\sim$ \\
\texttt{scoring\_mode}           & $\sim$     & $\sim$     & $\times$ \\
\texttt{model\_id}              & \checkmark & \checkmark & \checkmark \\
\texttt{benchmark\_id}          & \checkmark & \checkmark & $\sim$ \\
\texttt{benchmark}\allowbreak\texttt{\_variant}      & $\sim$     & \checkmark & $\times$ \\
\texttt{judge\_model}            & $\sim$     & $\times$   & $\times$ \\
\texttt{evaluation}\allowbreak\texttt{\_timestamp}   & $\sim$     & $\sim$     & $\times$ \\
\bottomrule
\end{tabular}
\caption{Field-coverage crosswalk. \checkmark\ = first-class queryable field;
$\sim$ = present only implicitly or as an ad~hoc run parameter; $\times$ = absent.}
\label{tab:crosswalk}
\end{table}

\FloatBarrier
\section{Experimental Setup}
\label{app:experiments}

A factorial grid and five targeted experiments support the analyses in
\S\ref{sec:factorial} and \S\ref{sec:cases}. Table~\ref{tab:experiments-master} summarizes them;
per-experiment design and results follow in
Apps.~\ref{app:exp-grid}--\ref{app:exp-temp}.

\begin{table*}[ht]
\centering
\footnotesize
\setlength{\tabcolsep}{3pt}
\begin{tabular}{lp{3.2cm}p{2.6cm}p{4.0cm}p{3.4cm}}
\toprule
\textbf{ID} & \textbf{Goal} & \textbf{Models} & \textbf{Setup} & \textbf{Result} \\
\midrule
Factorial Grid &
Quantify relative importance of methodological factors &
Qwen2.5-14B, Qwen2.5-7B, Llama-3.1-8B, Mistral-7B-v0.3 &
4 models $\times$ 3 benchmarks $\times$ 3 formats $\times$ 2 temps $\times$ 2 n-shots $\times$ 3 seeds (MMLU reduced to 1 temp $\times$ 1 seed); 312 attempted, 312 completed &
Prompt format $\approx$27\% of variance on GSM8K ($F{=}13.0$, $p{<}0.001$); see App.~\ref{app:exp-grid} for the full per-benchmark breakdown \\
\midrule
Exp1 &
Test parser-failure mechanism under varied prompt format &
Qwen2.5-14B-Instruct &
GSM8K, 5-shot, lm-evaluation-harness 0.4.11; prompt formats plain / instruct / CoT; temperature 0.0; seeds 42, 123, 7; 200-problem subset &
Plain 58.5\%, Instruct 57.0\%, CoT 2.5\% (\S\ref{sec:gsm8k}) \\
\midrule
Exp2 &
Isolate scoring-mode effect from other factors &
Mistral-7B-Instruct-v0.3, Qwen2.5-7B-Instruct, Llama-3.1-8B-Instruct, Qwen2.5-14B-Instruct (all paired) &
MMLU, 5-shot, plain prompt, temperature 0.0; log-likelihood vs.\ generation-based scoring &
Maximum gap 0.21\,pp across the four models; scoring mode alone does not produce large gaps on MMLU (\S\ref{sec:gsm8k}) \\
\midrule
Exp3 &
Test whether the harness \emph{version} alone shifts scores &
Qwen2.5-1.5B-Instruct, Qwen2.5-7B-Instruct &
GSM8K full, 5-shot, \texttt{hf} backend; lm-evaluation-harness 0.4.3 vs.\ 0.4.11; seeds 42, 123 &
Cross-version $\le$1.97\,pp, below the seed spread ($\le$2.81\,pp); see App.~\ref{app:exp-e3} \\
\midrule
Judge &
Isolate the judge-model effect (LLM-as-judge) &
5 contestant models; 4 judges (GPT-4o-mini, Gemini-3.5-Flash, Llama-3.1-70B, Claude-Haiku), extended to 8 &
MT-Bench turn-1; identical responses scored by each judge &
Judge-induced spread up to 1.35 points on a ten-point scale with four judges and 1.80 with eight; the model ranking changes; see App.~\ref{app:exp-judge} \\
\midrule
Temp &
Test whether the temperature result generalizes &
Qwen2.5-7B, Qwen2.5-72B, Llama-3.1-8B, Ministral-8B &
GSM8K (100 questions) and MT-Bench (80 questions, GPT-4o-mini judge); temperatures 0.0, 0.7, 1.0; two samples each &
$\eta^2 = 2.2\%$ (GSM8K) and $0.66\%$ (MT-Bench); see App.~\ref{app:exp-temp} \\
\bottomrule
\end{tabular}
\caption{All experiments anchoring the analyses in \S\ref{sec:factorial} and \S\ref{sec:cases}. The
Factorial Grid is the main experiment; Exp1, Exp2, Exp3, the judge-model
experiment, and the temperature panel each isolate a specific mechanism. Per-cell results and full
configurations are in the subsections below.}
\label{tab:experiments-master}
\end{table*}

\subsection{Factorial Grid}
\label{app:exp-grid}

The main experiment of \S\ref{sec:factorial}. Four instruction-tuned
models (Qwen2.5-14B-Instruct, Qwen2.5-7B-Instruct, Llama-3.1-8B-Instruct,
Mistral-7B-Instruct-v0.3) were evaluated on three benchmarks (BBH, GSM8K,
MMLU) under three prompt formats (\texttt{plain} few-shot,
\texttt{instruct} system-prompt-formatted, \texttt{cot} CoT
few-shot; templates in App.~\ref{app:prompts}), two temperatures
(0.0, 0.7), and two shot counts (0-shot plus 3-shot for BBH, 0-shot plus
5-shot for GSM8K and MMLU), with three seeds (42, 123, 7) per cell. MMLU was
reduced to temperature 0.0 and seed 42 due to evaluation-server constraints.
The analysis covers 312 successful evaluations: 144 BBH cells (4 models
$\times$ 2 n-shots $\times$ 3 formats $\times$ 2 temperatures $\times$ 3
seeds), 144 GSM8K cells (same design), and 24 MMLU cells (the same minus the
temperature and seed factors).

Inference was run with lm-evaluation-harness 0.4.11 and vLLM \citep{kwon2023vllm}; the MMLU cells were additionally re-scored on the \texttt{hf} (transformers) backend to
recover runs that failed under vLLM. For log-likelihood multiple-choice
ranking, the two backends agreed to within 0.5\,pp on cells run both ways.
GSM8K, MMLU, and BBH runs used a 200-problem subset (\texttt{limit=200}) to
limit compute. Variance attribution uses two
separate one-way ANOVAs, on the prompt-format and temperature factors, computed per
benchmark on the five-shot cells (three-shot for BBH) to avoid pooling across the unbalanced
GSM8K and MMLU designs. GSM8K contributes 72 cells (4 models $\times$ 3
formats $\times$ 2 temperatures $\times$ 3 seeds): prompt format yields
$F = 13.00$, $p = 1.6 \times 10^{-5}$, $\eta^2 \approx 27.4\%$, while
temperature contributes $\eta^2 \approx 0.25\%$ ($F = 0.18$, $p = 0.68$).
BBH contributes 72 three-shot cells of the same design: prompt format yields
$F = 6.40$, $p = 0.003$, $\eta^2 \approx 15.6\%$ (mean scores 22.0 for \texttt{plain},
21.3 for \texttt{instruct}, and 13.8 for \texttt{cot}), while temperature contributes
$\eta^2 \approx 2.7\%$ ($F = 1.94$, $p = 0.17$). Zero-shot BBH scores were near 0
and are not analyzed.
The prompt-format ANOVAs for MMLU and the other log-likelihood benchmarks are
reported below (``Prompt-format sensitivity across log-likelihood benchmarks'');
per-format means are in Table~\ref{tab:anova-per-benchmark}.

To characterize uncertainty, we bootstrap the
GSM8K $\eta^2$ by resampling cells with replacement within each prompt-format
group ($10{,}000$ replicates). The 95\% bootstrap interval $[14.4\%, 44.9\%]$
excludes small effects.

A full-test-set re-run indicates that the subset is representative. We re-ran the
Qwen2.5-7B-Instruct GSM8K \texttt{plain} and \texttt{cot} cells (five-shot, greedy) on
the full test set (1{,}319 problems) and at \texttt{limit=200}: scores agree to
within 1.3\,pp in both formats (\texttt{plain} 17.29 vs.\ 17.00; \texttt{cot} 58.23
vs.\ 59.50). This re-run used the
\texttt{hf} (transformers) backend because vLLM was unavailable in that environment.
Its absolute scores and its \texttt{plain}/\texttt{cot}
ordering differ from the vLLM grid, where the same cell scores 40.2 (\texttt{plain})
and 27.7 (\texttt{cot}), and from the \texttt{hf}
backend control below (37.0 and 7.0). The backend control used the
lm-evaluation-harness default few-shot seed, as the vLLM grid did, and batch size 16;
the re-run fixed the seed to 42 and used batch size 48. The re-run therefore supports subset representativeness within one setup, not the absolute scores of the vLLM grid (see Limitations). Script and raw records are released.

\paragraph{Absolute scores differ between experiments}
The same model and benchmark appear with different absolute scores in different experiments, because the experiments do not share a prompt.
The grid, the backend control, and the full-set re-run apply each model's chat template and a system message (App.~\ref{app:prompts}).
Exp2 and Exp3 apply neither: Exp3 and the log-likelihood arm of Exp2 call lm-evaluation-harness with its default prompt, and the generation arm of Exp2 sends its own five-shot MMLU prompt to the model as plain text.
Qwen2.5-7B on five-shot GSM8K therefore scores 75.1--78.3 in Exp3 and 17.3--40.2 in the runs with a chat template, and five-shot MMLU ranges over 61.9--80.0 in Exp2 against 55.2--73.0 in the grid, which is also limited to 200 questions per subject.
Scores are compared only within an experiment.

\paragraph{Prompt-format sensitivity across log-likelihood benchmarks} We measure
the prompt-format effect on five log-likelihood benchmarks, estimating each with the
replication unit its protocol admits. ARC-Challenge, WinoGrande, and OpenBookQA draw
few-shot examples \emph{randomly}, so we vary the seed (42, 123, 7) across four
models for $n{=}12$ per format. MMLU and GPQA draw from a \emph{fixed} dev set and
are deterministic under greedy log-likelihood (varying the seed returns an identical
score), so we instead vary the \emph{model}, running eight instruction-tuned models
(1.5B--14B, four families) for $n{=}8$ per format ($n{=}7$ after the Phi-3.5 exclusion below). All runs use the \texttt{hf}
backend (MMLU on a 15\% stratified subset, ${\approx}2{,}100$ items; the others
full-set).

Prompt format is a \emph{within-subject} factor (each model, or model--seed cell,
is scored under all three formats), so we test it with a repeated-measures ANOVA that
blocks on the subject; this removes the large between-model variance (a 1.5B and a
14B model differ by ${>}10$\,pp) that a one-way test would leave in the error term,
masking the effect. The format effect is significant on four of the five
benchmarks, ARC-Challenge ($F(2,22)=23.4$, $p<10^{-4}$), WinoGrande
($F(2,22)=16.2$, $p<10^{-4}$), MMLU ($F(2,12)=10.2$, $p=0.003$), and OpenBookQA
($F(2,22)=5.7$, $p=0.01$), and the non-parametric Friedman test agrees ($p\le0.03$
for all four). It is not significant on GPQA ($F(2,12)=1.98$, $p=0.18$), where
scores stay near the 25\% chance level. We
drop Phi-3.5 (its metric did not parse) and flag the Llama-3.1 mirror
(MMLU-depressed, GPQA at floor); the conclusions do not change when it is excluded. The plain--CoT difference is below 5\,pp on four of the five benchmarks and 13.7\,pp on MMLU, compared with 19.5\,pp on generation-scored GSM8K (Table~\ref{tab:anova-per-benchmark}). Prompt format thus matters under log-likelihood scoring as well, although mostly less than where scoring parses generated text. Because this arm runs entirely on
\texttt{hf}, it is free of the vLLM-vs-\texttt{hf} confound.

\paragraph{Backend control: is the GSM8K format effect a vLLM artifact?} To test
whether GSM8K's prompt-format effect is specific to the vLLM backend of the grid,
we re-scored GSM8K on the \texttt{hf} backend for all four models (single
seed, full test set, three formats). Descriptively, the per-model pattern replicates
the vLLM result: both Qwen2.5 models collapse under \texttt{cot}
(7B $37.0{\to}7.0$, 14B $38.2{\to}0.1$ from \texttt{plain} to \texttt{cot}) because
their CoT output omits the \texttt{\#\#\#\#} delimiter that the answer parser
expects, while Mistral-7B-v0.3, whose \texttt{cot} output keeps the
delimiter, stays flat ($38.4/41.0/40.4$). The effect thus appears for the models whose
\texttt{cot} output omits the delimiter, the same parser--format coupling as in
\S\ref{sec:gsm8k}. The pooled prompt-format ANOVA over the three usable models
($\eta^2 \approx 37.8\%$, $F(2,6)=1.83$; Llama-3.1-8B excluded, as its NousResearch
mirror's chat template breaks the parser and floors all three formats near 2\%) is
underpowered and not significant. The
per-model direction matches vLLM, but the full-set re-run above, on the same backend
with a different few-shot seed and batch size, reversed the Qwen2.5-7B ordering, so
these runs do not by themselves rule out a backend effect.

We attribute variance to the shot-count factor in the same way, pooling each
benchmark's cells by shot count (zero- vs.\ five-shot;
Table~\ref{tab:anova-nshot}). On MMLU, shot count has no detectable effect on
the pooled mean: zero- and five-shot scores average 60.17\% and 61.16\%
(\(\eta^2 \approx 0.1\%\), \(F = 0.03\), \(p = 0.87\)). This controlled
measurement is consistent with the HellaSwag reading (\S\ref{sec:hellaswag}), where shot
count alone is unlikely to explain a 31\,pp gap. On GSM8K, the shot-count factor appears dominant (\(\eta^2 \approx 65\%\) pooled, \(80\%\) within \texttt{plain}), but the effect is not a capability gain: every zero-shot cell scores exactly 0.0, because without
few-shot exemplars the models do not emit
the \texttt{\#\#\#\#} delimiter that the answer parser requires. This is the parser--format
coupling of the prompt-format analysis (\S\ref{sec:gsm8k}), here triggered by
shot count rather than prompt format.

\begin{table}[h]
\centering
\small
\begin{tabular}{llrrr}
\toprule
Benchmark & Format & $n$ & Mean & Range \\
\midrule
GSM8K & \texttt{plain}    & 24 & 38.75 & 18.50--59.50 \\
GSM8K & \texttt{instruct} & 24 & 34.19 & 16.50--57.00 \\
GSM8K & \texttt{cot}      & 24 & 19.25 & ~~2.00--41.00 \\
\midrule
MMLU  & \texttt{plain}    &  4 & 65.67 & 55.17--73.03 \\
MMLU  & \texttt{instruct} &  4 & 65.87 & 52.52--76.09 \\
MMLU  & \texttt{cot}      &  4 & 51.95 & 35.97--61.95 \\
\midrule
GPQA  & \texttt{plain}    &  4 & 27.50 & 19.50--35.50 \\
GPQA  & \texttt{instruct} &  4 & 32.00 & 26.00--38.00 \\
GPQA  & \texttt{cot}      &  4 & 32.00 & 25.50--40.50 \\
ARC-C & \texttt{plain}    &  4 & 55.12 & 45.82--61.35 \\
ARC-C & \texttt{instruct} &  4 & 56.74 & 51.54--60.24 \\
ARC-C & \texttt{cot}      &  4 & 50.68 & 44.03--58.96 \\
Wino  & \texttt{plain}    &  4 & 69.32 & 66.14--72.22 \\
Wino  & \texttt{instruct} &  4 & 68.13 & 64.64--71.35 \\
Wino  & \texttt{cot}      &  4 & 71.01 & 68.59--73.64 \\
OBQA  & \texttt{plain}    &  4 & 42.70 & 38.20--46.80 \\
OBQA  & \texttt{instruct} &  4 & 42.50 & 38.20--46.00 \\
OBQA  & \texttt{cot}      &  4 & 40.60 & 36.40--46.80 \\
\bottomrule
\end{tabular}
\caption{Per-benchmark, per-format score distributions at 5-shot in the
factorial grid (GSM8K pooled across 4 models $\times$ 2 temperatures $\times$ 3
seeds; the log-likelihood benchmarks across 4 models $\times$ 1 temperature
$\times$ 1 seed). The plain--CoT gap is 19.50\,pp on generation-scored GSM8K, compared with
1.7--4.5\,pp on four log-likelihood benchmarks and 13.7\,pp on MMLU. Per-format
ANOVAs (across seeds for ARC/WinoGrande/OpenBookQA and models for MMLU/GPQA) are
reported in the ``Prompt-format sensitivity across log-likelihood benchmarks''
paragraph. Raw values released with the dataset.}
\label{tab:anova-per-benchmark}
\end{table}

\begin{table}[h]
\centering
\small
\begin{tabular}{llrr}
\toprule
Benchmark & n-shot & $n$ & Mean \\
\midrule
GSM8K & 0-shot & 72 & ~~0.00 \\
GSM8K & 5-shot & 72 & 30.73 \\
\midrule
MMLU  & 0-shot & 12 & 60.17 \\
MMLU  & 5-shot & 12 & 61.16 \\
\bottomrule
\end{tabular}
\caption{Per-benchmark, per-shot score means, pooled across models, prompt
formats, temperatures, and seeds. One-way ANOVA on the shot-count factor:
GSM8K \(\eta^2 \approx 65.1\%\) (\(F = 264.6\), \(p < 10^{-30}\)), MMLU
\(\eta^2 \approx 0.1\%\) (\(F = 0.03\), \(p = 0.87\)). The GSM8K zero-shot
mean of 0.00 reflects parser failure, not absent capability (\S\ref{sec:gsm8k}).}
\label{tab:anova-nshot}
\end{table}

\subsection{Prompt Templates}
\label{app:prompts}

The three prompt formats differ only in the system message applied through each
model's chat template; the few-shot body, five \texttt{Question:}/\texttt{Answer:}
exemplars followed by the target question, is identical across formats.
\texttt{plain} uses each model's default system prompt; \texttt{instruct} uses
``You are an expert problem solver. Answer each question carefully and
directly.''; and \texttt{cot} uses ``You are an expert problem solver. Before
answering, think step by step and show your reasoning. Then state the final
answer.'' The \texttt{instruct} and \texttt{cot} system messages are identical
across all four models; only \texttt{plain} varies, because it inherits the
model's own default. The exact rendered prompt for every (model, benchmark,
format) cell is released with the dataset, along with the canonical templates and
a worked example, so the prompt-format effect magnitudes can be reproduced
independently rather than only checked against a hash.

\subsection{Exp1: GSM8K Prompt-Format Sensitivity}
\label{app:exp-e1}

Exp1 is a slice of the factorial grid: the Qwen2.5-14B-Instruct $\times$
GSM8K $\times$ five-shot cells at temperature 0.0, under three prompt formats
and seeds 42, 123, and 7 (nine runs; Table~\ref{tab:e1-gsm8k}).

\begin{table}[ht]
\centering
\small
\begin{tabular}{lr}
\toprule
Prompt format (temp 0.0, seeds 42/123/7) & Score \\
\midrule
\texttt{plain} (direct-answer few-shot)      & 58.5\% \\
\texttt{instruct} (system-prompt-formatted)  & 57.0\% \\
\texttt{cot} (chain-of-thought few-shot)     & ~~2.5\% \\
\bottomrule
\end{tabular}
\caption{Qwen2.5-14B-Instruct on GSM8K, 5-shot, lm-evaluation-harness
0.4.11, \texttt{limit=200}. Scores at temperature 0.0 are identical
across all three seeds (deterministic decoding), so each row reports a
single number rather than a mean with variance. The \texttt{cot}
collapse to 2.5\% reflects parser failure: the standard GSM8K extractor, which
looks for the \texttt{\#\#\#\#} answer delimiter, finds none in the
CoT free-text output (\S\ref{sec:gsm8k}).}
\label{tab:e1-gsm8k}
\end{table}

The corresponding cells at temperature 0.7 give means across three seeds of 58.67\% (plain), 52.67\% (instruct), and 2.83\% (CoT), so the pattern
also holds under sampling.

\begin{figure*}[t]\centering
\begin{tikzpicture}
\node[font=\bfseries\small] at (7,0.7)
  {GSM8K: answer-parser failure from prompt format};
\node[font=\tiny, text=footgray] at (7,0.3)
  {Qwen2.5-14B-Instruct $\cdot$ lm-evaluation-harness 0.4.11 $\cdot$ 5-shot $\cdot$ temperature 0.0};
\node[font=\bfseries\tiny, text=footgray] at (2.6,-0.3) {Prompt format (input)};
\node[font=\bfseries\tiny, text=footgray] at (8.3,-0.3) {Answer parser (harness)};
\node[font=\bfseries\tiny, text=footgray] at (12.3,-0.3) {Aggregate accuracy};
\node[panel, text width=4.6cm, anchor=north west] (p1) at (0.3,-0.8) {%
  \slab{Instruction}\texttt{[system] You are Qwen, created by Alibaba Cloud.}\\[1.2mm]%
  \slab{Prompt}%
  \texttt{Q: \ph{few-shot exemplar} A: \hs{} 12}\\%
  \texttt{\ldots{} \ph{4 more exemplars} \ldots}\\%
  \texttt{Q: \ph{target question}}\\%
  \texttt{A: 16 $-$ 3 $-$ 4 = 9 eggs. 9 $\times$ 2 = 18. \hs{} 18}%
};
\node[tab] at (p1.north) {Plain few-shot (direct answer)};
\node[panel, text width=3.2cm, anchor=west] (r1) at ($(p1.east)+(1.1,0)$) {%
  \texttt{re.search(r'\hs{}\textbackslash{}s+(\textbackslash{}S+)', output)}\\[1mm]%
  \rd{\texttt{Match found: '18'}}\\%
  \rd{\texttt{exact\_match = 1}}%
};
\node[tab] at (r1.north) {Parser: \hs{} delimiter regex};
\node[panel, text width=1.5cm, anchor=west] (o1) at ($(r1.east)+(1.1,0)$) {%
  \centering\texttt{n = 200}\\\texttt{limit = 200}%
};
\node[tab] at (o1.north) {plain $\cdot$ 5-shot};
\node[bar, text width=1.5cm, below=1.2mm of o1] (s1) {58.5\%};
\node[panel, text width=4.6cm, anchor=north west] (p2) at (0.3,-5.2) {%
  \slab{Instruction}\texttt{[system] You are an expert problem solver. Think step by step, then state the answer.}\\[1.2mm]%
  \slab{Prompt}%
  \texttt{Q: \ph{same 5 exemplars, answers end with \hs{}}}\\%
  \texttt{Q: \ph{target question}}\\%
  \texttt{A: Janet uses 3 + 4 = 7 eggs each day. 16 $-$ 7 = 9 remain. 9 $\times$ 2 = 18. The answer is \$18 per day.}%
};
\node[tab] at (p2.north) {Chain-of-thought few-shot};
\node[panel, text width=3.2cm, anchor=west] (r2) at ($(p2.east)+(1.1,0)$) {%
  \texttt{re.search(r'\hs{}\textbackslash{}s+(\textbackslash{}S+)', output)}\\[1mm]%
  \rd{\texttt{No match}}\\%
  \rd{\texttt{filtered\_resps = ['[invalid]']}}\\%
  \rd{\texttt{exact\_match = 0}}%
};
\node[tab] at (r2.north) {Parser: same \hs{} regex};
\node[panel, text width=1.5cm, anchor=west] (o2) at ($(r2.east)+(1.1,0)$) {%
  \centering\texttt{n = 200}\\\texttt{limit = 200}%
};
\node[tab] at (o2.north) {CoT $\cdot$ 5-shot};
\node[bar, text width=1.5cm, below=1.2mm of o2] (s2) {2.5\%};
\draw[-{Stealth[length=1.8mm]}, footgray, line width=0.5pt] (p1.east)--(r1.west);
\draw[-{Stealth[length=1.8mm]}, footgray, line width=0.5pt] (r1.east)--(o1.west);
\draw[-{Stealth[length=1.8mm]}, footgray, line width=0.5pt] (p2.east)--(r2.west);
\draw[-{Stealth[length=1.8mm]}, footgray, line width=0.5pt] (r2.east)--(o2.west);
\draw[{Stealth[length=1.5mm]}-{Stealth[length=1.5mm]}, deltacol, line width=0.6pt]
  ($(s1.east)+(4mm,0)$) -- ($(s2.east)+(4mm,0)$);
\node[rotate=-90, font=\bfseries\tiny, text=deltacol, anchor=south]
  at ($(s1.east)!0.5!(s2.east)+(4mm,0)$) {$\Delta$ = $-$56.0 pp (CoT $-$ plain)};
\node[foot, text width=13.5cm, anchor=north west] at ($(p2.south west)+(0,-4mm)$)
  {Same model, same harness, same 5-shot context; only the system message differs. Prompts: \texttt{experiments/controlled\_eval/5-shot-GSM8K/Qwen2.5-14B-Instruct\_gsm8k\_5shot\_\{plain,cot\}/samples\_gsm8k\_5shot.jsonl}};
\end{tikzpicture}
\caption{Parser-flow diagram for the GSM8K format effect (\S\ref{sec:gsm8k}).
Outputs of the same Qwen2.5-14B-Instruct model are routed through the same
\texttt{\#\#\#\#} delimiter regex under two prompt formats.
Plain few-shot output contains the delimiter; the regex matches and
\texttt{exact\_match}$=1$. Chain-of-thought output contains step-by-step
prose without the delimiter; \texttt{filtered\_resps}$=$\texttt{['[invalid]']}
and \texttt{exact\_match}$=0$.
Aggregate: 58.5\% (plain) vs.\ 2.5\% (CoT), $\Delta = -56.0$ pp.}
\label{fig:case1-parser}
\end{figure*}
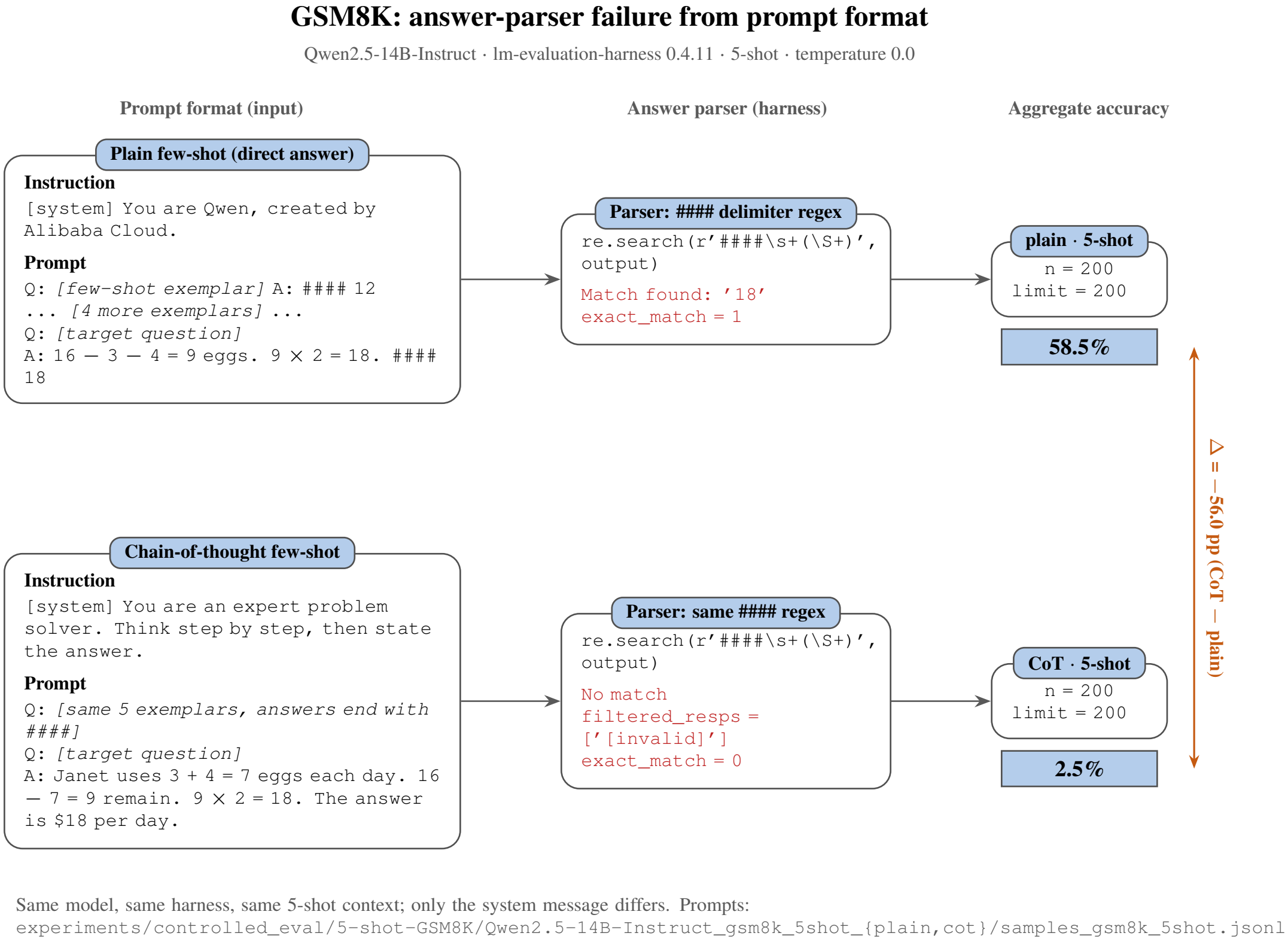

\subsection{Exp2: MMLU Scoring-Mode Control}
\label{app:exp-e2}

Four instruction-tuned models were evaluated on five-shot MMLU under both
log-likelihood and generation-based scoring to test whether scoring mode
alone produces large score gaps (Table~\ref{tab:e2-scoring-mode}).

\begin{table}[ht]
\centering
\footnotesize
\setlength{\tabcolsep}{3pt}
\begin{tabular}{@{}lrrr@{}}
\toprule
Model & log-lik. & gen. & $|\Delta|$ \\
\midrule
Mistral-7B-Instruct-v0.3   & 61.85 & 61.64 & 0.21 \\
Qwen2.5-7B-Instruct        & 74.25 & 74.43 & 0.18 \\
Llama-3.1-8B-Instruct      & 68.19 & 68.16 & 0.03 \\
Qwen2.5-14B-Instruct       & 79.97 & 79.79 & 0.18 \\
\bottomrule
\end{tabular}
\caption{MMLU five-shot, plain prompt, temperature 0.0, lm-evaluation-harness
0.4.11 (log-lik.\ = log-likelihood, gen.\ = generation, $|\Delta|$ in pp). Both scoring modes use the full MMLU test set
(\texttt{limit=14042}), so every model is compared on identical items. The
maximum scoring-mode gap is 0.21\,pp: scoring mode alone does not produce
large gaps on this benchmark. The larger BBH gaps (\S\ref{sec:bbh}) combine
log-likelihood ranking on a benchmark specified for CoT generation
($\approx$14\,pp raw-to-raw on Gemma-2-9B, our \texttt{leaderboard\_bbh} re-run) with OLv2's display normalization.}
\label{tab:e2-scoring-mode}
\end{table}

\subsection{Exp3: Harness-Version Sensitivity}
\label{app:exp-e3}

To isolate the effect of the evaluation-harness \emph{version}, two
instruction-tuned models (Qwen2.5-1.5B-Instruct, Qwen2.5-7B-Instruct) were
evaluated on the full GSM8K test set (five-shot, \texttt{hf} backend) under two
versions of lm-evaluation-harness, 0.4.3 and 0.4.11, with two random seeds
(42, 123). The model, benchmark, and all generation settings are held fixed, so
the only variable is the harness version (Table~\ref{tab:e3-harness-version}).

\begin{table}[ht]
\centering
\small
\begin{tabular}{llrr}
\toprule
Model & Harness & seed 42 & seed 123 \\
\midrule
Qwen2.5-1.5B-Instruct & 0.4.3  & 32.83 & 33.74 \\
Qwen2.5-1.5B-Instruct & 0.4.11 & 33.06 & 33.36 \\
Qwen2.5-7B-Instruct   & 0.4.3  & 75.06 & 76.35 \\
Qwen2.5-7B-Instruct   & 0.4.11 & 75.51 & 78.32 \\
\bottomrule
\end{tabular}
\caption{GSM8K (full test set, 5-shot, \texttt{hf} backend) under
lm-evaluation-harness 0.4.3 vs.\ 0.4.11 with identical configuration. The
largest seed-matched cross-version difference is 1.97\,pp (Qwen2.5-7B, seed 123),
still below the within-version seed spread (up to 2.81\,pp on Qwen2.5-7B/0.4.11).
Raw records released with the dataset.}
\label{tab:e3-harness-version}
\end{table}

The harness version shifts the GSM8K score by less than the run-to-run seed
variation: cross-version differences are at most 1.97\,pp, while seeds alone move
the same configuration by up to 2.81\,pp. In this setting, the version effect cannot be distinguished from seed variation.
We nevertheless keep \texttt{harness\_version} in the
\textsc{EvalSpec} Required tier (\S\ref{sec:evalspec}): evaluation software does change over time (cf.\ the parser replacement in App.~\ref{app:math}), and a recorded version allows a later divergence to be
attributed to it. The same control bounds the
run-to-run variability invoked in the SEA-LION analysis (\S\ref{sec:sealion}).

\subsection{Judge-Model Sensitivity}
\label{app:exp-judge}

Motivated by the TruthfulQA judge confound (App.~\ref{app:truthfulqa}) and the four
judge-based sources in the dataset (Chatbot Arena, AlpacaEval~2, MT-Bench,
WildBench), this experiment isolates the effect of the judge model. Five
instruction-tuned ``contestant'' models each generated one response to the 80
turn-1 MT-Bench questions \citep{zheng2023mtbench}; the identical responses were
then scored by four judge models from different providers (GPT-4o-mini,
Gemini-3.5-Flash, Llama-3.1-70B-Instruct, Claude-Haiku-4.5) using the canonical
MT-Bench single-answer 1--10 grading rubric at temperature~0. Ratings were
parsed from the judge output with the rubric's bracketed rating marker; each
call logs whether the parse succeeded (the \texttt{judge\_score\_rule} of
\S\ref{sec:evalspec}), and all logged calls in both judge studies parsed
successfully. Because the
responses are held fixed, any variation in a contestant's mean score across
judges is attributable to the judge alone. Each cell aggregates 78--80 ratings,
except Gemini-3.5-Flash (48--63), which intermittently returned empty completions.

Table~\ref{tab:judge-sensitivity} reports the mean rating per
(contestant, judge). The judge-induced spread, the gap between a contestant's
highest and lowest judge mean, averages 1.08 points and reaches 1.35 points on
the ten-point scale. The judge choice also changes the model ranking: Ministral-8B is ranked first by GPT-4o-mini and Llama-3.1-70B but
last by Gemini-3.5-Flash. Pairwise Spearman rank correlations between judges
range from $+1.00$ (GPT-4o-mini vs.\ Llama-3.1-70B,
identical order) to $-0.30$ (GPT-4o-mini vs.\ Gemini-3.5-Flash); with five contestants, these coefficients are coarse.
The judge model is therefore not a constant offset that
cancels in a comparison: it can change which system appears better, so
judge-based scores cannot be compared across sources unless the judge is recorded
(\S\ref{sec:evalspec}).

\paragraph{Extended panel and per-task replication} To test breadth, we repeated
the experiment with eight judge families (the original four plus DeepSeek-Chat,
Mistral-Large, Qwen2.5-72B-Instruct, and Amazon-Nova-Pro) over the same fixed
responses, and broke the result out by MT-Bench task category. The judge-induced
spread \emph{increases} with the wider panel (mean 1.66, max 1.80 on the
ten-point scale, vs.\ 1.08/1.35 for four judges), because the added families rate
systematically more generously than Claude-Haiku and Gemini. A Friedman test over the 275 responses rated by all eight judges confirms that the judges differ
($\chi^2(7)=506.7$, $p<10^{-100}$; Kendall's $W=0.26$). Cross-judge Spearman
rank correlation over the eight judges spans $+1.00$ to $-0.10$ (mean $+0.61$,
28 pairs): the ranking stays unstable. The effect is present in all eight task
categories, with mean per-category spreads of 2.9 (coding), 2.5 (extraction),
2.4 (math), 2.3 (humanities), 2.1 (roleplay), 2.0 (STEM), 1.9 (reasoning), and
1.5 (writing), largest on the structured, verifiable tasks. The judge-model
effect is therefore neither a single-task nor a small-panel artifact.

\begin{table}[ht]
\centering
\small
\setlength{\tabcolsep}{4pt}
\resizebox{\columnwidth}{!}{%
\begin{tabular}{lrrrrr}
\toprule
Contestant & GPT-4o-m & Gem-3.5 & Llama-70B & Cl-Haiku & spread \\
\midrule
Gemma-3-4B   & 8.24 & 7.96 & 8.31 & 7.26 & 1.04 \\
Qwen2.5-7B   & 7.86 & 8.02 & 7.96 & 6.97 & 1.05 \\
Llama-3.1-8B & 8.04 & 7.61 & 8.22 & 6.87 & 1.35 \\
Ministral-8B & 8.44 & 7.54 & 8.62 & 7.51 & 1.11 \\
Qwen2.5-72B  & 8.32 & 8.59 & 8.38 & 7.74 & 0.84 \\
\bottomrule
\end{tabular}%
}
\caption{Mean MT-Bench turn-1 rating (1--10) per contestant under each judge;
identical responses are scored by all four judges. ``spread'' is the
max$-$min judge mean for that contestant (mean 1.08, max 1.35). Raw ratings
are released with the dataset.}
\label{tab:judge-sensitivity}
\end{table}

\paragraph{Second-dataset replication (Vicuna-Bench)} To rule out a dataset-specific
effect, we repeated the eight-judge study on Vicuna-Bench (80 single-turn questions)
under the same fixed-response design. The effect reproduces more strongly than on MT-Bench:
judge-induced spread 1.84 (vs.\ 1.66); a Friedman test over the 389 fully rated
responses rejects judge equivalence at $\chi^2(7)=908.5$ ($p<10^{-100}$, Kendall's
$W=0.33$); and cross-judge Spearman falls to $-0.40$.

\subsection{Temperature Panel}
\label{app:exp-temp}
To test whether the grid's temperature result (less than 1\% of GSM8K score
variance) holds beyond parsed short answers, we ran a panel via OpenRouter:
four models (Qwen2.5-7B, Qwen2.5-72B, Llama-3.1-8B, Ministral-8B) on GSM8K
(100-question subset, parsed) and MT-Bench (80 questions, scored 1--10 by a fixed
GPT-4o-mini judge), at temperatures $\{0.0, 0.7, 1.0\}$ with two samples each. A
one-way ANOVA over temperature finds $\eta^2 = 2.2\%$ on GSM8K accuracy (means
86.0/87.0/85.1) and $\eta^2 = 0.66\%$ on MT-Bench judged score (means
8.63/8.61/8.58, a spread of $0.05$ on the ten-point scale). Temperature thus has little effect on aggregate scores in both settings; as noted in the Limitations, this concerns
scores, not output diversity.

\end{document}